\documentclass[10pt,letterpaper,journal]{IEEEtran}
\usepackage[T1,OT1]{fontenc}
\usepackage[letterpaper,margin=1in]{geometry}
\usepackage{amsmath,amssymb,amsthm,graphicx,booktabs,url,refcount}
\usepackage[nocompress]{cite}

\newcommand{\literal}[1]{{\fontencoding{T1}\selectfont #1}}
\newtheorem{theorem}{Theorem}
\newtheorem{lemma}{Lemma}
\newtheorem{proposition}{Proposition}
\newtheorem{corollary}{Corollary}
\newtheorem{conjecture}{Conjecture}
\theoremstyle{definition}

\theoremstyle{remark}
\newtheorem{remark}{Remark}

\newcommand{\E}{\mathbb{E}}
\newcommand{\vE}{v_{\mathrm E}}
\newcommand{\cP}{\mathcal{P}_R}
\newcommand{\cH}{\mathcal{H}}
\newcommand{\cK}{\mathcal{K}}
\newcommand{\lam}{\lambda}
\newcommand{\bb}{\mathfrak b}

\newcommand{\ubar}{\bar{u}}
\newcommand{\Pph}{\tilde P_{\lam,N}}
\newcommand{\Rlo}{R_{-}}
\newcommand{\Rhi}{R_{+}}
\newcommand{\Rmx}{R_{\max}}
\DeclareMathOperator{\Var}{Var}
\begin{document}
\sloppy
\title{When Does a Zero Symbol Improve Secrecy? Optimal Signaling for Peak-Constrained Gaussian Wiretap Channels}
\author{Gang~Liu, Guosheng~Xu, and~Guoai~Xu%
\thanks{(Corresponding author: Guosheng Xu.)}%
\thanks{Gang Liu and Guosheng Xu are with the School of Cyberspace Security, Beijing University of Posts and Telecommunications, Beijing 100876, China (e-mail: gang.liu@bupt.edu.cn; guoshengxu@bupt.edu.cn). Gang Liu is also with Trans-Asia Gas Pipeline Company Limited, Beijing, China.}%
\thanks{Guoai Xu is with the School of Computer Science and Technology, Harbin Institute of Technology, Shenzhen 518055, China (e-mail: xga@hit.edu.cn).}%
\thanks{Original certificates and Lean checker: Zenodo v1.0.0, doi:~10.5281/zenodo.24584843. The fixed-constellation computations accompany this article in \literal{wiretap\_verification.zip}.}}

\maketitle
\begin{abstract}
Does adding a zero symbol to phase modulation improve secrecy when the eavesdropper's noise variance is unknown? We compare a fixed nine-point input with the best constant-modulus input under the same peak constraint on a degraded Gaussian wiretap channel. The competitor can choose its radius and phase distribution separately for each noise-variance ratio. At normalized peak amplitude 2.4, adding zero to eight equally spaced phases gains more than 0.02185 bits per complex channel use throughout the ratio interval from 1.5 to 3, and more than 0.03846 bits at ratio two. The gain persists through ratio five and over a range of zero-symbol probabilities. At every ratio of six or greater, the same eight phases without zero outperform this fixed nine-point input; reducing the zero-symbol probability can restore the gain at some such ratios. The capacity problem explains why zero appears: in every dimension an endpoint inequality determines outer-sphere optimality, and immediately above the critical peak the unique optimal input mixes zero with the outer sphere. For nine dimension--noise pairs we certify where this mixture ceases to be optimal.
\end{abstract}
\begin{IEEEkeywords}
Amplitude constraints, constellation shaping, physical-layer security, secrecy capacity, wiretap channels.
\end{IEEEkeywords}
\section{Introduction}
Under a hard peak constraint, when does varying the radius give a higher secrecy rate than phase signaling alone on a degraded wiretap channel~\cite{wyner1975,leung1978}? A fixed nine-point input can use less mean energy than the outer circle and beat every constant-modulus input, even one adapted to the eavesdropper. The ordering reverses when the eavesdropper is sufficiently noisy.

Bashar et al.~\cite{bashar2012} analyze finite-alphabet secrecy rates. Shen et al.~\cite{shen2024} optimize ASK/QAM symbol probabilities and design multilevel polar codes. In optical links~\cite{mostafa2015}, Pham and Ishihara~\cite{pham2025} average Eve's gain over uniformly distributed locations. Bloch et al.~\cite{bloch2008} study secrecy outage under quasi-static fading; compound models account for the worst state~\cite{liang2009,bjelakovic2013}. Our gain holds at every noise ratio in $[1.5,5]$ without a prior on Eve's noise variance.

\subsection{What is known about the first new radius?}
For the scalar wiretap channel, Ozel, Ekrem, and Ulukus proved discreteness under amplitude and variance constraints and gave numerical examples of ternary and four-point optimal signaling~\cite{ozel2015}. For the degraded vector channel the optimal input is isotropic with finitely many support radii~\cite{dytso2018wiretap}. Favano, Barletta, and Dytso characterized outer-sphere optimality under a sign-change hypothesis; their numerical solutions suggested that the next mass appears at zero, and they asked when a mixture of zero and the sphere is optimal~\cite[Remark~1, Thm.~3, Sec.~10]{favano2023}. Numerical methods for the scalar problem~\cite{barletta2022} can suggest such transitions, but a solution on a grid cannot exclude a better input between grid points. For a single receiver, Smith established discreteness in the scalar case~\cite{smith1971}, and Shamai and Bar-David obtained finitely many amplitudes with uniform phase in the quadrature case~\cite{shamai1995}. Neither optimizes a difference of receiver rates. Related point-to-point support transitions~\cite{sharma2010,dytso2019} do not settle this question: subtracting two positive curvature terms can reverse their sign.

\subsection{Contributions and scope}
\begin{enumerate}
\item Theorem~\ref{thm:robust} compares a fixed nine-point input with the best constant-modulus law at each noise ratio. At the nominal zero-symbol probability $\hat\lambda\simeq0.1715$, the input wins throughout $[1.5,5]$ and loses to the same eight phases without zero for $v_{\rm E}\ge6$. Section~\ref{sec:tolerance} shows that the gain on $[1.5,5]$ holds for every zero-symbol probability in $[0.05,0.18]$.
\item Theorems~\ref{thm:shell} and~\ref{thm:mix} characterize the first change of support in every dimension. Comparing the two Gaussian kernels makes the outer sphere's radial secrecy information density strictly convex in squared radius. Just above the critical peak, the unique optimal law over the full input ball mixes zero with the sphere. The zero mass is first order and the rate gain second order in the endpoint density excess.
\item Theorems~\ref{thm:cert}--\ref{thm:exact} certify the end of this mixture regime for nine dimension--noise pairs. For the complex channel at noise ratio two, Theorem~\ref{thm:ring} certifies a subsequent interval on which the optimal law has two positive radii.
\end{enumerate}

Section~\ref{sec:model} gives the model, and Section~\ref{sec:phase} compares finite constellations. Sections~\ref{sec:shell}--\ref{sec:ring} characterize the capacity-achieving laws; Section~\ref{sec:design} discusses the implications for signaling. Information quantities are in nats unless stated otherwise. Rates in bits are per use of the entire $n$-dimensional channel. The technical supplement (Appendices~\ref{app:shell}--\ref{app:verify}, Lemmas~\ref{lem:tails}--\ref{lem:semi}) gives integral derivations, cell tests, and reproduction details.

\section{Model and Optimality Conditions}
\label{sec:model}

\subsection{Channel}

Fix $n\ge1$, $\vE>1$, and $R>0$. The legitimate receiver (Bob) and the eavesdropper (Eve) observe
\begin{equation}
Y_v=X+\sqrt v\,Z,\qquad v\in\{1,\vE\},\qquad \|X\|\le R,
\label{eq:model}
\end{equation}
with $Z\sim\mathcal N(0,I_n)$. Let $\cP$ be the set of distributions on the closed ball $B(0,R)$, $W_v(\cdot|x)=\mathcal N(x,vI_n)$ and $f_{P,v}=\int W_v(\cdot|x)dP(x)$. Since $\vE>1$, the channel is stochastically degraded. Because the secrecy capacity depends only on the conditional marginals, we may and do assume the physically degraded coupling $Y_{\vE}=Y_1+\sqrt{\vE-1}\,Z'$ with $Z'\sim\mathcal N(0,I_n)$ independent of $(X,Z)$; then~\cite{wyner1975,leung1978}
\begin{equation}
\begin{aligned}C_s(R)&=\max_{P\in\cP}F(P),\\ F(P)&=I_P(X;Y_1)-I_P(X;Y_{\vE}).\end{aligned}
\label{eq:cs}
\end{equation}
Here $\vE$ is the Eve-to-Bob noise-variance ratio. The model normalizes the legitimate noise to unit variance per real dimension, so $R^2/n$ is the peak signal-to-noise ratio (SNR) of the legitimate link. We denote a standard $m$-dimensional Gaussian by $Z_m$ and the first coordinate vector by $e_1$. A complex scalar link $Y_{\mathrm B}=h_{\mathrm B}X_{\mathbb C}+N_{\mathrm B}$, $Y_{\mathrm E}=h_{\mathrm E}X_{\mathbb C}+N_{\mathrm E}$ with $N_{\mathrm B}\sim\mathcal{CN}(0,\sigma_{\mathrm B}^2)$, $N_{\mathrm E}\sim\mathcal{CN}(0,\sigma_{\mathrm E}^2)$ and $|X_{\mathbb C}|\le A$ reduces to~\eqref{eq:model} with $n=2$, $X=\frac{\sqrt2|h_{\mathrm B}|}{\sigma_{\mathrm B}}(\operatorname{Re}X_{\mathbb C},\operatorname{Im}X_{\mathbb C})$, $R=\sqrt2|h_{\mathrm B}|A/\sigma_{\mathrm B}$, and $\vE=\sigma_{\mathrm E}^2|h_{\mathrm B}|^2/(\sigma_{\mathrm B}^2|h_{\mathrm E}|^2)$. A block of $K$ such symbols under a total amplitude constraint gives $n=2K$, and a real scalar link gives $n=1$, in which case the ``sphere'' of radius $R$ is the pair $\{-R,R\}$.

The capacity characterizations assume that the transmitter knows $\vE$. The fixed nine-point design of Theorem~\ref{thm:robust} uses only a range for $\vE$, with no prior distribution on that range. Channel phases can be absorbed by rotations since the noise and peak constraint are isotropic. For $\vE\le1$ Bob's channel is degraded with respect to Eve's and the secrecy capacity is zero.

\subsection{Optimality Conditions}

The secrecy information density is
\begin{equation}
\begin{aligned}\xi_P(x)&=D(W_1(\cdot|x)\|f_{P,1})\\[-1pt]
 &\quad-D(W_{\vE}(\cdot|x)\|f_{P,\vE}),\quad F(P)=\int\xi_P\,dP .\end{aligned}
\label{eq:xi}
\end{equation}

\begin{lemma}\label{lem:kkt}
The maximum in~\eqref{eq:cs} is attained, $F$ is strictly concave on $\cP$, and the maximizer is unique and spherically symmetric. For all $P,P'\in\cP$,
\begin{equation}
\begin{aligned}F(P')-F(P)&=\int\xi_P\,d(P'-P)-D(f_{P',1}\|f_{P,1})\\&\quad+D(f_{P',\vE}\|f_{P,\vE}),\end{aligned}
\label{eq:klid}
\end{equation}
and the sum of the last two terms is nonpositive. Consequently, $P$ is optimal if and only if $\xi_P(x)\le F(P)$ for all $\|x\|\le R$, with equality $P$-almost everywhere.
\end{lemma}

\begin{proof}
Step 1 (existence). For $P\in\cP$,
\begin{equation*}
\frac{e^{-(\|y\|+R)^2/(2v)}}{(2\pi v)^{n/2}}\le f_{P,v}(y)\le
\frac{e^{-(\|y\|-R)_+^2/(2v)}}{(2\pi v)^{n/2}}.
\end{equation*}
Hence $|\ln f_{P,v}(y)|\le C(1+\|y\|^2)$ uniformly in $P$, and the tails are uniformly Gaussian. The set $\cP$ is weakly compact, weak convergence gives pointwise convergence of the output densities, and dominated convergence gives continuity of the output entropies and of $F$.

Step 2 (concavity and symmetry). Under the degraded coupling, $Y_1$ given $(X,Y_{\vE})$ is Gaussian with covariance $\frac{\vE-1}{\vE}I_n$, so $F(P)=I(X;Y_1|Y_{\vE})=h(Y_1|Y_{\vE})-\frac n2\ln(2\pi e\frac{\vE-1}{\vE})$. The conditional entropy is concave in the joint law of $(Y_1,Y_{\vE})$, which is affine in $P$. For $O$ drawn from the Haar measure $\mu$ on the orthogonal group, $F(P^O)=F(P)$ by isotropy, and concavity gives $F(\int P^O\,d\mu(O))\ge F(P)$.

Step 3 (strict concavity and uniqueness). The Gaussian degradation kernel is strictly positive because $\vE>1$. Let $P\ne P'$, $t\in(0,1)$ and $\bar P=tP+(1-t)P'$. Since $h(Y_v|X)$ does not depend on the input, $F(P)=h(f_{P,1})-h(f_{P,\vE})+\text{const}$, and the identity $h(f_{\bar P,v})=t\,h(f_{P,v})+(1-t)h(f_{P',v})+t\,D(f_{P,v}\|f_{\bar P,v})+(1-t)D(f_{P',v}\|f_{\bar P,v})$ gives
\begin{equation*}
\begin{gathered}F(\bar P)=t[F(P)+\Delta(P)]+(1-t)[F(P')+\Delta(P')],\\
\Delta(P)=D(f_{P,1}\|f_{\bar P,1})-D(f_{P,\vE}\|f_{\bar P,\vE}).\end{gathered}
\end{equation*}
All divergences are finite because $f_{\bar P,v}\ge t f_{P,v}$. Under the degraded coupling, the joint density of $(Y_1,Y_{\vE})$ is $f_{P,1}(y_1)\varphi_{\vE-1}(y_{\vE}-y_1)$, and the chain rule gives $\Delta(P)=\E_P\big[D(P_{Y_1|Y_{\vE}}\|\bar P_{Y_1|Y_{\vE}})\big]\ge0$. If $\Delta(P)=0$, the two conditional densities coincide, i.e., $f_{P,1}(y_1)/f_{\bar P,1}(y_1)=f_{P,\vE}(y_{\vE})/f_{\bar P,\vE}(y_{\vE})$ for almost every $(y_1,y_{\vE})\in\mathbb R^{2n}$. Fixing $y_{\vE}$ shows that $f_{P,1}/f_{\bar P,1}$ is a.e.\ constant, hence equal to $1$, so $f_{P,1}=f_{\bar P,1}$ and $P=\bar P$ because Gaussian convolution is injective; this contradicts $P\ne P'$. Hence $\Delta(P)>0$, and $F$ is strictly concave. The maximizer is therefore unique, and since $F(P^O)=F(P)$ for every orthogonal $O$, it is spherically symmetric.

Step 4 (identity~\eqref{eq:klid}). For each $v$, $I_{P'}(X;Y_v)=\int D(W_v(\cdot|x)\|f_{P,v})\,dP'(x)-D(f_{P',v}\|f_{P,v})$; subtracting the two identities and using $F(P)=\int\xi_P\,dP$ gives~\eqref{eq:klid}. The kernel from $Y_1$ to $Y_{\vE}$ is the same for $P'$ and $P$, so $D(f_{P',\vE}\|f_{P,\vE})\le D(f_{P',1}\|f_{P,1})$ by data processing.

Step 5 (KKT conditions). Sufficiency is immediate from~\eqref{eq:klid}; neither symmetry nor finiteness of the support of $P'$ is used. For necessity, let $P_t=(1-t)P+t\delta_x$. The envelope bounds of Step~1 make $W_v(\cdot|x)^2/f_{P,v}$ integrable, so the divergence terms in~\eqref{eq:klid} with $P'=P_t$ are $O(t^2)$, because $D(f_{P_t,v}\|f_{P,v})\le\chi^2(f_{P_t,v}\|f_{P,v})=t^2\chi^2(W_v(\cdot|x)\|f_{P,v})$, and $\frac{d}{dt}F(P_t)|_{0+}=\xi_P(x)-F(P)\le0$. Since $\int\xi_P\,dP=F(P)$, equality holds $P$-a.e.
\end{proof}

\subsection{Radial Reduction and Two Identities}

For spherically symmetric $P$ the density $\xi_P$ is radial; write $\Phi_P(s)=\xi_P(\sqrt s\,e_1)$, $s\ge0$. By Lemma~\ref{lem:kkt}, checking $\Phi_P(s)\le F(P)$ on $[0,R^2]$ covers every direction. Let $U_R$ be uniform on the sphere of radius $R$ and
\begin{equation}
P_{\lam}=\lam\delta_0+(1-\lam)U_R,\qquad 0\le\lam<1 ,
\label{eq:mix}
\end{equation}
so that $\lam$ is the mass at the origin (the probability of the zero symbol), and write $\Phi_\lam=\Phi_{P_\lam}$. Put $\nu=n/2$ and write $\mathsf F_k(x)={}_0F_1(;\nu+k;x)$ for $k=0,1,\ldots$. Define
\begin{equation}
\begin{aligned}L_v(q)&=\mathsf F_0(R^2q/(4v^2)),\\M_{\lam,v}(q)&=\lam+(1-\lam)e^{-R^2/(2v)}L_v(q).\end{aligned}
\label{eq:LM}
\end{equation}
Then $f_{U_R,v}(y)=\varphi_v(y)e^{-R^2/(2v)}L_v(\|y\|^2)$ and $f_{P_\lam,v}(y)=\varphi_v(y)M_{\lam,v}(\|y\|^2)$, with $\varphi_v$ the $\mathcal N(0,vI_n)$ density. Write $Q_{m,v,s}=\|\sqrt s\,e_1+\sqrt vZ_m\|^2$. Since $D(W_v(\cdot|x)\|\varphi_vM)=\|x\|^2/(2v)-\E\ln M(Q_{n,v,\|x\|^2})$,
\begin{equation}
\begin{aligned}\Phi_\lam(s)&=(1-\vE^{-1})s/2-\E\ln M_{\lam,1}(Q_{n,1,s})\\&\quad+\E\ln M_{\lam,\vE}(Q_{n,\vE,s}).\end{aligned}
\label{eq:Phi}
\end{equation}
By~\eqref{eq:klid}, the derivative of $F(P_\lam)$ in $\lam$ is $\xi_{P_\lam}(0)-\xi_{P_\lam}(Re_1)$:
\begin{equation}
\begin{aligned}\cH(\lam,R)&:=\partial_\lam F(P_\lam)=\Phi_\lam(0)-\Phi_\lam(R^2),\\
\cH_0(R)&:=\cH(0,R).\end{aligned}
\label{eq:H}
\end{equation}

\begin{lemma}\label{lem:radial}
Let $f$ be twice differentiable with $f,f',f''$ of at most polynomial growth. Then for $s\ge0$ (right derivatives at $s=0$)
\begin{equation}
\begin{aligned}\partial_s\E f(Q_{m,v,s})&=\E f'(Q_{m+2,v,s}),\\
\partial_s^2\E f(Q_{m,v,s})&=\E f''(Q_{m+4,v,s}).\end{aligned}
\label{eq:radial}
\end{equation}
\end{lemma}
\begin{proof}
The normalized variable $Q_{m,v,s}/v$ is distributed as $\chi^2_{m+2\eta}$ with $\eta\sim\mathrm{Pois}(s/(2v))$. Differentiating the Poisson weights gives
\begin{equation*}
\partial_s\E f(Q_{m,v,s})=\frac1{2v}\E\big\{f(v\chi^2_{m+2+2\eta})-f(v\chi^2_{m+2\eta})\big\}.
\end{equation*}
For the densities $p_k$ of $\chi^2_k$, $p_{k+2}-p_k=-2\,p_{k+2}'$, so integration by parts turns the right-hand side into $\E f'(v\chi^2_{m+2+2\eta})=\E f'(Q_{m+2,v,s})$. Iterating gives the second identity. Polynomial growth and Gaussian tails justify the interchanges.
\end{proof}

\begin{lemma}\label{lem:bracket}
$F(U_R)\le C_s(R)\le\frac n2\ln\frac{1+R^2/n}{1+R^2/(n\vE)}$.
\end{lemma}
\begin{proof}
The lower bound holds because $U_R$ is feasible. By the I--MMSE relation~\cite{guo2005}, applied to the degraded pair as in~\cite{bustin2009}, $F(P)=\frac12\int_{1/\vE}^1\mathrm{mmse}_X(\gamma)\,d\gamma$. The linear minimum mean-square error (MMSE) estimator gives, with $\kappa_j$ the eigenvalues of the covariance of $X$,
\begin{equation*}
\begin{aligned}\mathrm{mmse}_X(\gamma)&\le\sum_j\frac{\kappa_j}{1+\gamma\kappa_j},\\ F(P)&\le\frac12\sum_j\ln\frac{1+\kappa_j}{1+\kappa_j/\vE}.\end{aligned}
\end{equation*}
 Since $\sum_j\kappa_j\le\E\|X\|^2\le R^2$ and $x\mapsto\ln\frac{1+x}{1+x/\vE}$ is increasing and concave on $[0,\infty)$, Jensen's inequality shows that the sum is maximized by $\kappa_j=R^2/n$, which gives the upper bound.
\end{proof}

\section{Finite-Phase Realizations}
\label{sec:phase}

How much of the zero--sphere mixture's advantage survives with finitely many phases? Write $R_c$ for the last optimal single-sphere peak, $\lam^*$ for the best zero-symbol probability in the mixture family, and $\Rlo$ for a certified peak below the mixture endpoint (Sections~\ref{sec:shell}--\ref{sec:cert}). For $n=2$ replace the circle by $N$ equally spaced phases:
\begin{equation}
\Pph=\lam\delta_0+\frac{1-\lam}{N}\sum_{j=0}^{N-1}\delta_{R(\cos\frac{2\pi j}{N},\,\sin\frac{2\pi j}{N})}.
\label{eq:QM}
\end{equation}
This input has the same radial law, peak, and average energy as $P_\lam$. It has $N+1$ support points for $0<\lam<1$ and reduces to equiprobable $N$-PSK at $\lam=0$.

\begin{proposition}\label{prop:phase}
Let $\tilde f_v$ and $f_v$ be the output densities of $\Pph$ and $P_\lam$ at noise $v$. Then
\begin{equation}
\begin{aligned}0\le F(P_\lam)-F(\Pph)
 &=D(\tilde f_1\|f_1)-D(\tilde f_{\vE}\|f_{\vE})\\
 &\le\ln(1+\chi^2(\tilde f_1\|f_1)),\end{aligned}
\label{eq:phase}
\end{equation}
and, with $a=R^2/(2v)$ and $H_N(z)=\frac1N\sum_{j=0}^{N-1}I_0(2z\cos\frac{\pi j}N)-I_0(z)^2=2\sum_{\ell\ge1}I_{\ell N}(z)^2$,
\begin{equation}
\begin{aligned}\chi^2(\tilde f_v\|f_v)&=(1-\lam)^2e^{-2a}\int_0^\infty K_N(u)\,du,\\
K_N(u)&=\frac{e^{-u}H_N(2\sqrt{au})}{\lam+(1-\lam)e^{-a}{}_0F_1(;1;au)}.\end{aligned}
\label{eq:chiint}
\end{equation}
If $\lam^*\in[\lam_-,\lam_+]\ni\hat\lam$, then $\max_{\lam}F(P_\lam)-F(\tilde P_{\hat\lam,N})\le|\cH(\hat\lam,R)|\max\{|\lam_--\hat\lam|,|\lam_+-\hat\lam|\}+\ln\{1+\chi^2(\tilde f_1\|f_1)\}$. If, in addition, $P_{\lam^*}$ achieves $C_s(R)$, as for $R\in(R_c,\Rlo]$ and the pairs of Theorem~\ref{thm:cert}, the left-hand side equals $C_s(R)-F(\tilde P_{\hat\lam,N})$.
\end{proposition}
\begin{proof}
Step 1 (identity). The density $\xi_{P_\lam}$ is radial and the two inputs have the same radial law, so $\int\xi_{P_\lam}d(\Pph-P_\lam)=0$, and~\eqref{eq:klid} gives the equality in~\eqref{eq:phase}. Non-negativity follows from data processing through the degraded kernel, and the upper bound from $D\le\ln(1+\chi^2)$.

Step 2 ($\chi^2$ integral). With $x_j$ the nonzero points, $\|x_j\|=R$, we have
\begin{equation*}
\begin{aligned}\frac{\tilde f_v(y)-f_v(y)}{(1-\lam)\varphi_v(y)e^{-a}} &=
\frac1N\sum_j e^{\langle y,x_j\rangle/v}\\&\quad-I_0(R\|y\|/v),\end{aligned}
\end{equation*}
and $f_v$ is radial. Averaging the square of the bracket over the angle of $y$ gives $H_N(R\|y\|/v)$, and $R\|y\|/v=2\sqrt{au}$.

Step 3 (bracket). By the concavity of $\lam\mapsto F(P_\lam)$, $\max_\lam F(P_\lam)-F(P_{\hat\lam})=F(P_{\lam^*})-F(P_{\hat\lam})\le|\cH(\hat\lam,R)|\,|\lam^*-\hat\lam|$; adding~\eqref{eq:phase} with $\lam=\hat\lam$ gives the bound.
\end{proof}

For $\lambda>0$, the full integrand of~\eqref{eq:chiint}, including the constant prefactor, is bounded by $(1-\lam)^2e^{6a}e^{-u/2}/\lam$ (use $H_N(z)\le e^{2z}$ and $4\sqrt{au}\le u/2+8a$), which gives the tail bound $\frac{2(1-\lam)^2}{\lam}e^{6a-\ubar/2}$. Table~\ref{tab:phase} reports the resulting certificates. With the origin and $8$-ary phase-shift keying (8-PSK), the loss is below the structural gain, and at least $97.78\%$ of the gain is retained at the same peak.

\begin{table}[t]
\centering
\caption{Finite-phase certificates at $(n,\vE,R)=(2,2,2.4)$ with $\hat\lambda=0.17151544443037$. The loss upper bound is measured from $C_s(2.4)$ and includes weight rounding. Retained gain is the fraction of the continuous mixture's advantage over the best constant-modulus input. A dash means that the test did not certify a positive gain}
\label{tab:phase}
\begin{tabular}{cccc}
\toprule
phases & points & loss upper bound (bits) & retained gain\\
\midrule
4 & 5 & $0.17324$ & ---\\
8 & 9 & $8.7033\times10^{-4}$ & $\ge97.78\%$\\
16 & 17 & $2.8647\times10^{-10}$ & $\ge99.99999\%$\\
\bottomrule
\end{tabular}
\end{table}

\subsection{One fixed constellation against an uncertain eavesdropper}
Write $F_v(P)$ for $F(P)$ when the eavesdropper noise variance is $v$. Define the constant-modulus benchmark (in nats) by
\begin{equation}
B_v^{\rm cm}(R)=\sup_{0\le r\le R}\ \sup_{Q:\,Q(\|X\|=r)=1}F_v(Q).
\label{eq:bench}
\end{equation}
The competitor may choose any radius up to $R$ and any phase law separately for each $v$. By rotational averaging, $B_v^{\rm cm}(R)=\max_{0\le r\le R}F_v(U_r)$.

\begin{theorem}[A fixed nine-point input]\label{thm:robust}
Let $n=2$, $R=2.4$, and let $P_9$ assign mass $\hat\lambda=0.17151544443037$ to zero and mass $(1-\hat\lambda)/8$ to each of the eight equally spaced phases on the circle of radius $R$. Define $D_v=(F_v(P_9)-B_v^{\rm cm}(R))/\ln 2$ in bits per complex channel use. At $v=2$, $D_2>0.03846$. The uniform bounds are
\begin{equation}
\begin{aligned}
\inf_{1.5\le v\le3} D_v &> 0.02185,\\
\inf_{3\le v\le5} D_v &> 0.00132,\\
\sup_{6\le v\le10} D_v &< -0.00356,\\
\sup_{v\ge10} D_v &< -0.02322.
\end{aligned}
\label{eq:uniform}
\end{equation}
The last two upper bounds hold even when the competitor uses only the uniform outer circle $U_R$.
\end{theorem}

\begin{proof}
Step 1 (receiver rates). Let $S=R^2$, let $X_\lambda$ have mass $\lambda$ at zero and the remaining mass uniform on the unit circle, and write $J_\lambda(s)=I(X_\lambda;\sqrt{s}X_\lambda+Z_2)/\ln2$. Both $J_\lambda$ and $J_0$ increase with $s$ and are concave: by I--MMSE~\cite{guo2005} their derivatives are proportional to the estimation error, which cannot increase when the observation becomes less noisy. In bits the continuous mixture gives $C(v)=J_{\hat\lambda}(S)-J_{\hat\lambda}(S/v)$, and the benchmark is $\max_{0\le s\le S}[J_0(s)-J_0(s/v)]$. By Proposition~\ref{prop:phase},
\[
 C(v)-\ell_{\rm B}\le F_v(P_9)/\ln2\le C(v),
\]
where the Bob-only penalty $\ell_{\rm B}=\log_2(1+\chi^2(\tilde f_1\|f_1))<0.00087033$ is independent of $v$. At $v=2$ the benchmark is $F_2(U_R)$ by Theorem~\ref{thm:cert}(iii), and $C(2)-F_2(U_R)/\ln2>0.03933134$ by ball integration. This gives the point bound at $v=2$.

Step 2 (gain over all radii). Take $s_i=iS/288$. Write $J_0^+(s_i)$ for the certified upper endpoint of $J_0(s_i)$ and let $J_0^-$ interpolate its lower endpoints linearly. By concavity, $J_0^-\le J_0$ between nodes. On $[v_-,v_+]\times[s_i,s_{i+1}]$, monotonicity bounds the circle rate above by $J_0^+(s_{i+1})-J_0^-(s_i/v_+)$. Since $C(v)\ge C(v_-)$, a lower bound on $D_v$ throughout the noise cell is
\begin{equation}
 C(v_-)-\ell_{\rm B}-\max_{0\le i<288}
 \{J_0^+(s_{i+1})-J_0^-(s_i/v_+)\}.
 \label{eq:wide}
\end{equation}
On the 96 adjoining noise cells of width $1/64$ starting at $3/2$, the smallest lower endpoint in~\eqref{eq:wide} exceeds $0.02185$. The next 128 cells, ending at 5, give a lower bound above $0.00132$.

Step 3 (loss against the outer circle). Put $q=S/v$ and $q_k=kS/480$. For $q\in[q_k,q_{k+1}]$ the advantage over the outer circle alone is at most
\begin{equation}
 J_{\hat\lambda}(S)-J_0(S)+J_0(q_{k+1})-J_{\hat\lambda}(q_k).
 \label{eq:adverse}
\end{equation}
Continuous phase gives the upper bound directly. For $k=0,\ldots,47$ the largest upper endpoint is below $-0.02322$. These cells cover $0\le q\le S/10$, hence every finite $v\ge10$. Applying the same bound on 256 equal cells of $[S/10,S/6]$ gives an upper endpoint below $-0.00356$ for $6\le v\le10$. The integral enclosures and their audit are specified in the technical supplement, Appendix~\ref{app:verify}.
\end{proof}

\begin{figure*}[t]
\centering
\includegraphics[width=\textwidth]{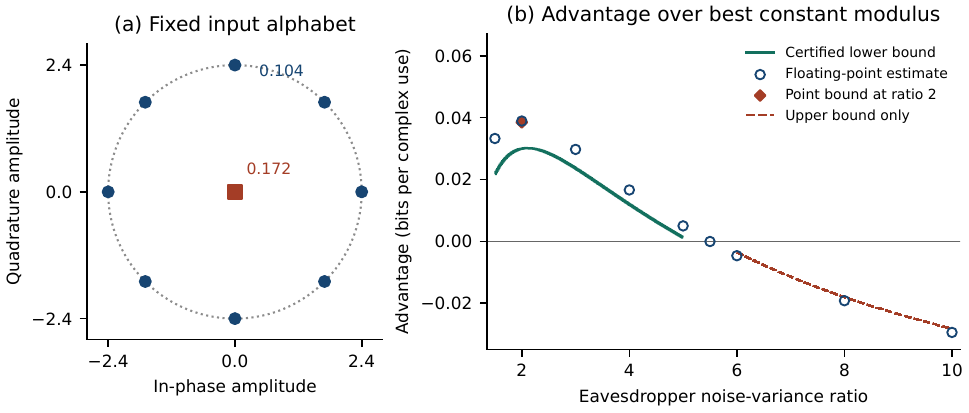}
\caption{Fixed nine-point input at $R=2.4$. (a) symbol probabilities (rounded) at zero and at each of the eight phases. (b) the steps bound the advantage over the best constant-modulus input from below on $[1.5,5]$; the diamond marks the sharper point bound at $v=2$. The dashed upper bound on $[6,10]$ uses the outer circle alone. Open circles are floating-point estimates, including the one in the unresolved interval $(5,6)$.}
\label{fig:fixed}
\end{figure*}

Fig.~\ref{fig:fixed} shows the bounds for one transmitter. Bob's peak signal-to-noise ratio is $R^2/2=2.88$ (4.59 dB); the $0.02185$-bit floor covers an Eve-to-Bob noise-variance ratio of 1.76 to 4.77 dB, and strict gain extends through 6.99 dB. The nine-point law uses $(1-\hat\lambda)R^2$ mean energy, about $17\%$ less than the outer circle. Its advantage therefore persists if a constant-modulus competitor is additionally required to match this mean energy. Both secrecy rates increase as Eve becomes noisier; eventually the zero symbol's cost on Bob's link outweighs its secrecy benefit. Continuity of the rates and maximization over the compact radius interval imply at least one tie in $(5,6)$, but neither its location nor uniqueness is certified.

\subsection{Zero-mass tolerance and matched eight-phase signaling}\label{sec:tolerance}
Keep the eight phases and $R=2.4$ fixed. Write $Q_\lambda=\tilde P_{\lambda,8}$, so $Q_0$ is equiprobable 8-PSK, and let $D_v(\lambda)$ be the advantage of $Q_\lambda$ over the best constant-modulus law in bits. The following ranges are sufficient:
\begin{align*}
D_v(\lambda)&>0.00775 &&(0.05\le\lambda\le0.25,\;1.5\le v\le3),\\
D_v(\lambda)&>0.00042 &&(0.05\le\lambda\le0.18,\;1.5\le v\le5).
\end{align*}
For fixed $v$, $Q_\lambda=(1-\lambda)Q_0+\lambda\delta_0$ is affine in $\lambda$, $F_v$ is concave by Lemma~\ref{lem:kkt}, and the comparator does not depend on $\lambda$. The minimum over a mass interval is therefore attained at an endpoint. Only the endpoint laws need integration.

We bound the endpoint rates as follows. Let $\ell_8=\log_2(1+\chi^2(\tilde f_1\|f_1))$ with $\lambda=0$ in Proposition~\ref{prop:phase}; thus the two densities correspond to 8-PSK and the uniform circle at Bob. Equation~\eqref{eq:chiint} gives $\ell_8<0.001056$ bits. Mixing both laws with the same zero-symbol output multiplies their density difference by $1-\lambda$ and leaves the denominator at least $(1-\lambda)f_1$. The mixed chi-square divergence is therefore at most $(1-\lambda)$ times the pure one. On a noise cell $[v_-,v_+]$ we bound the mixture rate below at $v_-$ and the circle rate above at $v_+$. On each squared-radius cell we extend the preceding secant to bound Bob's $J_0$ above; on the first cell we use slope $1$, since $J_0'(0)=1/(2\ln2)<1$. For Eve we use the chord joining lower bounds for $J_0(s/v_+)$ at the cell endpoints. The difference of the two affine bounds is maximized at an endpoint. Taking the worst cell for both endpoint masses gives the displayed bounds. The same test gives $D_{10}(0.05)>0.00394$.

The matched comparison changes only whether zero is sent: conditional on a nonzero symbol, both inputs use each of the same eight phases with probability $1/8$. At $\lambda=\hat\lambda$, the positive margins of Theorem~\ref{thm:robust} apply since $Q_0$ is a constant-modulus competitor. In the opposite direction $F_v(Q_0)/\ln2\ge F_v(U_R)/\ln2-\ell_8$. Subtracting the phase penalty from the certified outer-circle margins shows that $Q_0$ beats $Q_{\hat\lambda}$ by more than $0.00250$ bits on $[6,10]$ and $0.02216$ bits on $[10,\infty)$. Thus the reversal persists for the matched finite alphabets. As a floating-point check, direct integration for the two finite alphabets gives differences (nine minus eight) of $0.03942$, $0.00553$, and $-0.00411$ bits at $v=2,5,6$.

\section{Optimality of the Sphere}
\label{sec:shell}

Let $j_k$, $k\ge1$, be the positive zeros of $J_{\nu-1}$, $\Theta(t)=\sum_{k\ge1}e^{-j_k^2t}$, and
\begin{equation}
B_v(u)=\mathbf 1_{\{0<u<\frac1{2v}\}}\,(1-2vu)^{\nu-1}\,\Theta\!\Big(\frac{v^2u}{R^2(1-2vu)}\Big).
\label{eq:kernel}
\end{equation}

\begin{theorem}\label{thm:shell}
For $n\ge1$, $\vE>1$, $R>0$, and all $s\ge0$,
\begin{equation}
\begin{aligned}\Phi_0'(s)&=\tfrac{1-\vE^{-1}}2-\int_0^{1/2}(B_1-B_{\vE})(u)e^{-us}du,\\
\Phi_0''(s)&=\int_0^{1/2}u(B_1-B_{\vE})(u)e^{-us}du>0.\end{aligned}
\label{eq:poskernel}
\end{equation}
In particular, $\Phi_0''$ is decreasing. Consequently, $U_R$ achieves $C_s(R)$ if and only if $\cH_0(R)\le0$. There is a unique $R_c>0$ with $\cH_0(R_c)=0$; moreover, $\cH_0<0$ on $(0,R_c)$ and $\cH_0>0$ on $(R_c,\infty)$.
\end{theorem}

The proof rests on the following mechanism. By the Hadamard product of the Bessel function~\cite{dlmf}, $(\ln L_v)'$ is a sum of simple fractions $1/(v^2j_k^2/R^2+q)$ and hence the Laplace transform of the positive function $\Theta(v^2t/R^2)$. Averaging over the non-central $\chi^2$ law of the output at noise $v$ turns it into a Laplace transform in $s$ with kernel $B_v$. A larger noise variance shrinks the support of $B_v$ to $(0,\frac1{2v})$ and decreases the factor $\Theta(\cdot)$, whose argument grows with $v$. For $\nu\ge1$ it also decreases the factor $(1-2vu)^{\nu-1}$, and $B_1>B_{\vE}$ follows at once. For $n=1$ the factor $(1-2vu)^{-1/2}$ increases with $v$, and the comparison requires the finer fact that $\sqrt t\,\Theta(t)$ is decreasing, which is a consequence of the Jacobi triple product. In both cases $B_1>B_{\vE}$ pointwise, which is the positivity in~\eqref{eq:poskernel}.

With $r_\nu=I_\nu/I_{\nu-1}$, the relative de Bruijn identity~\cite{verdu2010} gives
\begin{equation}
\begin{aligned}\frac{2\cH_0(R)}{R^2}&=\int_1^{\vE}[b_0(v)+b_R(v)-1]\,\frac{dv}{v^2},\\
 b_x(v)&=\E r_\nu^2(R\|xe_1+\sqrt v Z_n\|/v).\end{aligned}
\label{eq:threshold}
\end{equation}
The Bessel ratio increases with its argument, and the noncentral chi law increases stochastically with noncentrality. The right-hand side is thus strictly increasing in $R$, with limits $-(1-\vE^{-1})$ and $1-\vE^{-1}$ at zero and infinity. This yields a unique threshold; Appendix~\ref{app:shell} gives the kernel and endpoint identities.

\begin{corollary}\label{cor:conj}
For every $n\ge1$ and $\sigma_2>\sigma_1>0$, the function $y\mapsto G_{\sigma_1,\sigma_2,R,n}(y)$ of~\cite[Eq.~(39)]{favano2023} is strictly increasing in $y^2$ on $(0,\infty)$; in particular, it changes sign at most once. Hence~\cite[Remark~1, Thm.~3]{favano2023} hold without the sign-change hypothesis for every $n\ge1$. The root $\bar R_n$ of the threshold equation of~\cite{favano2023} equals $R_c$, so the asymptotics $\lim_{n\to\infty}\bar R_n/\sqrt n=c(\sigma_1^2,\sigma_2^2)$ of~\cite[Thm.~4]{favano2023} describe the largest radius for which the sphere is optimal, unconditionally.
\end{corollary}

\begin{corollary}\label{cor:mono}
For fixed $n\ge1$, the critical radius $R_c(n,\vE)$ is strictly increasing in $\vE\in(1,\infty)$.
\end{corollary}
\begin{proof}
Write the integrand of~\eqref{eq:threshold} as $g(R,v)/v^2$. For fixed $R>0$, $g(R,\cdot)$ is strictly decreasing: $R\|\sqrt vZ\|/v=R\|Z\|/\sqrt v$ is strictly decreasing in $v$ and $r_\nu$ is strictly increasing, while $R\|Re_1+\sqrt vZ\|/v=w\|we_1+Z\|$ with $w=R/\sqrt v$ is stochastically decreasing in $v$, because $w$ decreases and the non-central $\chi$ law is stochastically increasing in its non-centrality. Let $1<v<v'$ and $R=R_c(n,v)$. Then $\int_1^{v}g(R,u)u^{-2}du=0$, and since $g(R,\cdot)$ is strictly decreasing, $g(R,v)<0$. Hence $g(R,u)<0$ for $u\in[v,v']$, and~\eqref{eq:threshold} gives $2\cH_0(R)/R^2=\int_v^{v'}g(R,u)u^{-2}du<0$ at noise ratio $v'$. By Theorem~\ref{thm:shell}, $R<R_c(n,v')$.
\end{proof}

\begin{remark}\label{rem:n1}
For $n=1$ the sphere consists of $\{-R,R\}$. Thus Theorem~\ref{thm:shell} gives an exact binary threshold where earlier work exhibited examples of discrete inputs~\cite{ozel2015}. Table~\ref{tab:rc} illustrates the monotonicity of $R_c$ with the eavesdropper noise variance.
\end{remark}

\begin{table}[t]
\centering
\caption{Critical radius $R_c(n,\vE)$. Every entry is the rounding of a certified bracket of width below $10^{-7}$ (Theorem~\ref{thm:cert2}). For the dimensions reported in~\cite[Table~1]{favano2023}, the column $\vE=10$ agrees with the floating-point values there in all reported digits}
\label{tab:rc}
\begin{tabular}{cccc}
\toprule
$n$ & $\vE=2$ & $\vE=10$ & $\vE=100$\\
\midrule
1 & 1.23118 & 1.51816 & 1.64736\\
2 & 1.79004 & 2.22130 & 2.42365\\
3 & 2.22571 & 2.76821 & 3.02676\\
4 & 2.59381 & 3.22912 & 3.53418\\
8 & 3.72788 & 4.64555 & 5.09083\\
\bottomrule
\end{tabular}
\end{table}

\section{Zero--Sphere Mixtures}
\label{sec:mix}

For $R>R_c$ the derivative $\cH_0(R)$ is positive, so adding mass at the origin increases $F$. This local improvement does not exclude better inputs supported on interior spheres. The following results establish optimality over the entire ball $B(0,R)$.

\begin{lemma}\label{lem:b}
Let $\bb_v(q)=e^{R^2/(2v)}/L_v(q)$, the ratio of the output densities of $\delta_0$ and $U_R$ at noise $v$. Then $0<\bb_v\le e^{R^2/(2v)}$, $\bb_v$ is completely monotone and log-convex, and $\bb_v''\ge0$ is decreasing.
\end{lemma}
\begin{proof}
The product $\bb_ve^{-R^2/(2v)}=\prod_k(1+R^2q/(v^2j_k^2))^{-1}$ is the Laplace transform of $\sum_k\omega_k$, where the $\omega_k$ are independent exponential variables with means $R^2/(v^2j_k^2)$, whose sum is finite. Laplace transforms of nonnegative random variables are completely monotone and log-convex, and $L_v\ge1$ gives the upper bound.
\end{proof}

Define
\begin{align}
m_R&=\Phi_0''(R^2),\qquad A_R=\E\,\bb_1''(\|Z_{n+4}\|^2),\nonumber\\
d_v&=\chi^2(f_{\delta_0,v}\|f_{U_R,v}),\qquad \cK_R=d_1-d_{\vE},\nonumber\\
T_R&=\sum_{v\in\{1,\vE\}}\max\{1,e^{R^2/(2v)}-1\}\,d_v,\nonumber\\
\lam_0(R)&=\min\Big\{\frac12,\ \frac{m_R}{m_R+2A_R},\ \frac{\cK_R}{\cK_R+2T_R}\Big\}.
\label{eq:consts}
\end{align}
The constant $m_R$ is positive by Theorem~\ref{thm:shell}, and $\cK_R$ is positive by Lemma~\ref{lem:Kvar}. The pair $(m_R,A_R)$ controls the radial curvature and thereby rules out interior radii, and the pair $(\cK_R,T_R)$ makes the optimal mass unique; neither pair alone suffices for a global statement.

\begin{lemma}\label{lem:radcurv}
For $0\le\lam<1$ and $0\le s\le R^2$, $\Phi_\lam''(s)\ge m_R-\frac{\lam}{1-\lam}A_R$.
\end{lemma}

\begin{lemma}\label{lem:Kvar}
Let $\psi_v=(f_{\delta_0,v}-f_{U_R,v})/f_{P_\lam,v}$. Then
\begin{equation}
\begin{aligned}\cK_\lam:=-\partial_\lam\cH&=\E\,\psi_1(Y_1)^2-\E\,\psi_{\vE}(Y_{\vE})^2\\&=\E\Var(\psi_1(Y_1)\mid Y_{\vE})>0,\end{aligned}
\label{eq:Kvar}
\end{equation}
with expectations under $P_\lam$, $\cK_0=\cK_R$, and $|\cK_\lam-\cK_R|\le\frac{\lam}{1-\lam}T_R$.
\end{lemma}

The logarithmic curvature bound and conditional-variance identity are proved in Appendix~\ref{app:curv}.

\begin{theorem}\label{thm:mix}
Fix $n\ge1$ and $\vE>1$. If
\begin{equation}
0<\cH_0(R)<\cK_R\,\lam_0(R)/2,
\label{eq:gate}
\end{equation}
then the capacity-achieving input is $P_{\lam^*}$ for a unique $\lam^*\in(0,\lam_0)$, and
\begin{equation}
\begin{aligned}\frac{2\cH_0}{3\cK_R}&\le\lam^*\le\frac{2\cH_0}{\cK_R},\\
\frac{\cH_0^2}{3\cK_R}&\le C_s(R)-F(U_R)\le\frac{\cH_0^2}{\cK_R}.\end{aligned}
\label{eq:bounds}
\end{equation}
There is $\epsilon>0$ such that~\eqref{eq:gate} holds for $R\in(R_c,R_c+\epsilon)$, and as $R\downarrow R_c$,
\begin{equation}
\begin{aligned}\lam^*(R)&=\frac{\cH_0(R)}{\cK_{R_c}}+o(\cH_0(R)),\\
C_s(R)-F(U_R)&=\frac{\cH_0(R)^2}{2\cK_{R_c}}+o(\cH_0(R)^2).\end{aligned}
\label{eq:law}
\end{equation}
\end{theorem}

\begin{proof}
Step 1 (optimality). For $0\le\lam\le\lam_0$ we have $\frac{\lam}{1-\lam}\le\frac{m_R}{2A_R}$ and $\frac\lam{1-\lam}\le\frac{\cK_R}{2T_R}$, so by Lemmas~\ref{lem:radcurv} and~\ref{lem:Kvar}, $\Phi_\lam''\ge m_R/2>0$ on $[0,R^2]$ and $\cK_R/2\le\cK_\lam\le3\cK_R/2$. Hence $\cH(\lam_0)\le\cH_0-\lam_0\cK_R/2<0<\cH(0)$ by~\eqref{eq:gate}, and since $\cK_\lam>0$ there is a unique root $\lam^*\in(0,\lam_0)$. At $\lam^*$, $\Phi_{\lam^*}(0)=\Phi_{\lam^*}(R^2)$, and since $F(P_{\lam^*})=\lam^*\Phi_{\lam^*}(0)+(1-\lam^*)\Phi_{\lam^*}(R^2)$, this common value is $F(P_{\lam^*})$. Strict convexity of $\Phi_{\lam^*}$ on $[0,R^2]$ puts all other values below it, and Lemma~\ref{lem:kkt} applies over the whole ball.

Step 2 (bounds). From $\cH_0=\int_0^{\lam^*}\cK_t\,dt$ and the bounds on $\cK_t$ we obtain $\lam^*\cK_R/2\le\cH_0\le3\lam^*\cK_R/2$. For $t\le\lam_0$, $\cH(t)\in[\cH_0-\frac32\cK_Rt,\cH_0-\frac12\cK_Rt]$, and integrating, $\cH_0\lam-\frac34\cK_R\lam^2\le F(P_\lam)-F(U_R)\le\cH_0\lam-\frac14\cK_R\lam^2$. Evaluating the lower bound at $\lam=2\cH_0/(3\cK_R)$, which is below $\lam_0/3$ by~\eqref{eq:gate}, and maximizing the upper bound gives~\eqref{eq:bounds}, because $C_s(R)=F(P_{\lam^*})$ with $\lam^*\le\lam_0$.

Step 3 (transition law). The constants $m_R,\cK_R,A_R,T_R$ are continuous in $R$ (Appendix~\ref{app:reg}), with $m_{R_c},\cK_{R_c}>0$. Thus $\lam_0$ is bounded away from $0$ near $R_c$, while $\cH_0(R)\downarrow0$ as $R\downarrow R_c$, which gives $\epsilon$. Joint continuity of $\cK_\lam$ in $(\lam,R)$ and $\lam^*\to0$ give $\cH_0=\lam^*\cK_{R_c}(1+o(1))$ and $C_s-F(U_R)=\cH_0\lam^*-\frac12\cK_{R_c}\lam^{*2}(1+o(1))$, i.e.,~\eqref{eq:law}. The small parameter is $\cH_0(R)$, so $\cH_0'(R_c)\ne0$ is not needed.
\end{proof}

\begin{remark}\label{rem:gate}
Theorem~\ref{thm:mix} reduces global optimality to the verification of four positive quantities and one inequality. These can be enclosed rigorously for any fixed $(n,\vE)$; Section~\ref{sec:cert} does so for the nine pairs of Table~\ref{tab:regimes}. The mixture keeps the peak at $R$ and reduces the average energy to $(1-\lam^*)R^2$; the mass $\lam$ is a probability of transmitting the zero symbol, not a power fraction allocated to artificial noise.
\end{remark}

\section{End of the Mixture Regime}
\label{sec:exit}

Let $R>R_c$. The map $\lam\mapsto\cH(\lam,R)$ is strictly decreasing (Lemma~\ref{lem:Kvar}), positive at $\lam=0$, and must become negative, because $F(P_0)=F(U_R)>0$ and $F(P_\lam)\to F(\delta_0)=0$ as $\lam\to1$. Hence $\cH(\cdot,R)$ has a unique root $\lam^*(R)\in(0,1)$, which is the maximizer of $F(P_\lam)$ over $\lam$.

\begin{proposition}\label{prop:exit}
For $\lam\in[0,1)$,
\begin{equation}
\begin{aligned}\Phi_\lam'(0)&=(1-\vE^{-1})/2-\E(\ln M_{\lam,1})'(Q_{n+2,1,0})\\&\quad+\E(\ln M_{\lam,\vE})'(Q_{n+2,\vE,0}),\end{aligned}
\label{eq:dphi0}
\end{equation}
where $Q_{n+2,v,0}=v\|Z_{n+2}\|^2$. If $R\le R_c$, no $P_\lam$ with $\lam\in(0,1)$ achieves $C_s(R)$. If $R>R_c$ and some $P_\lam$ with $\lam\in(0,1)$ achieves $C_s(R)$, then $\lam=\lam^*(R)$ and $\Phi'_{\lam^*(R)}(0)\le0$. In particular, if $\Phi'_{\lam^*(R)}(0)>0$, the (unique) capacity-achieving input is not a zero--sphere mixture.
\end{proposition}
\begin{proof}
Formula~\eqref{eq:dphi0} is Lemma~\ref{lem:radial} applied to~\eqref{eq:Phi} at $s=0$. If $R\le R_c$, then $\cH(\lam,R)<\cH_0(R)\le0$ for $\lam\in(0,1)$ by Lemma~\ref{lem:Kvar}, so $F(P_\lam)<F(U_R)$. If $P_\lam$ is optimal, Lemma~\ref{lem:kkt} forces $\Phi_\lam(0)=\Phi_\lam(R^2)=F(P_\lam)$, i.e., $\cH(\lam,R)=0$, and $\Phi_\lam(s)\le\Phi_\lam(0)$ for $s\in[0,R^2]$; hence $\Phi_\lam'(0)\le0$.
\end{proof}

Because $\Phi$ is a function of $s=\|x\|^2$, the equation $\Phi'_\lam(0)=0$ expresses the vanishing of the second radial derivative of $\xi_{P_\lam}$ at the origin. Proposition~\ref{prop:exit} is therefore the radial, wiretap counterpart of the condition~\cite[Eq.~(40)]{sharma2010} under which a support point at the origin of the scalar AWGN channel splits into two. To state its consequence, define
\begin{equation}
\begin{aligned}R_2&=\sup\{R'>R_c:\ C_s(R)=F(P_{\lam^*(R)})\\[-2pt]
&\hspace{6em}\text{for every }R\in(R_c,R']\},\\
R_{\mathrm e}&=\inf\{R>R_c:\ \Phi'_{\lam^*(R)}(0)>0\}.\end{aligned}
\label{eq:R2}
\end{equation}
Theorem~\ref{thm:mix} gives $R_2>R_c$, and Proposition~\ref{prop:exit} gives $R_2\le R_{\mathrm e}$. Section~\ref{sec:cert} proves $R_2=R_{\mathrm e}$ for the nine pairs of Table~\ref{tab:regimes} (Theorem~\ref{thm:exact}). We conjecture that this holds in general.

\begin{conjecture}\label{conj:R2}
For every $n\ge1$ and $\vE>1$, $R_2=R_{\mathrm e}$; that is, the zero--sphere mixture remains the capacity-achieving input exactly as long as its radial secrecy information density does not increase away from the origin.
\end{conjecture}

The conjecture has a global and a local part. The local part reduces to three non-degeneracy conditions at $R_{\mathrm e}$, which our certificates verify for the nine pairs. Write $g(R)=\Phi'_{\lam^*(R)}(0)$ and $G_R=\Phi_{\lam^*(R)}-\Phi_{\lam^*(R)}(0)$.

\begin{proposition}\label{prop:local}
Let $R_{\mathrm e}<\infty$ and suppose that, at $R=R_{\mathrm e}$, (i) $G_R''<0$ on $[0,t_1]$ for some $t_1>0$; (ii) $G_R<0$ on $[t_1,R^2)$ and $G_R'(R^2)>0$; and (iii) $g$ is differentiable at $R_{\mathrm e}$ with $g'(R_{\mathrm e})>0$. Then there is $\delta>0$ such that $P_{\lam^*(R)}$ achieves $C_s(R)$ for every $R\in[R_{\mathrm e}-\delta,R_{\mathrm e}]$ and no zero--sphere mixture achieves $C_s(R)$ for $R\in(R_{\mathrm e},R_{\mathrm e}+\delta)$. Consequently, $R_2=R_{\mathrm e}$ if and only if $P_{\lam^*(R)}$ is optimal for all $R\in(R_c,R_{\mathrm e}-\delta]$.
\end{proposition}
\begin{proof}
By Appendix~\ref{app:reg}, $G_R$, $G_R'$, and $G_R''$ are jointly continuous in $(R,s)$, and $\lam^*$ is continuous (implicit function theorem, $\partial_\lam\cH=-\cK_\lam<0$). By compactness, (i) and (ii) persist for $R$ near $R_{\mathrm e}$: there are $\delta,\eta>0$ such that, for $|R-R_{\mathrm e}|\le\delta$, $G_R''<0$ on $[0,t_1]$, $G_R'>0$ on $[R^2-\eta,R^2]$, and $G_R<0$ on $[t_1,R^2-\eta]$. Since $G_R(R^2)=-\cH(\lam^*(R),R)=0$, the last two give $G_R\le0$ on $[t_1,R^2]$. By continuity of $g$ and the definition of $R_{\mathrm e}$ as an infimum, $g(R_{\mathrm e})=0$; by (iii), after shrinking $\delta$ we have $g\le0$ on $[R_{\mathrm e}-\delta,R_{\mathrm e}]$ and $g>0$ on $(R_{\mathrm e},R_{\mathrm e}+\delta)$. If $g(R)\le0$, then $G_R'(0)\le0$ and $G_R''<0$ give $G_R\le0$ on $[0,t_1]$, so $P_{\lam^*(R)}$ is optimal by Lemma~\ref{lem:kkt}; if $g(R)>0$, no zero--sphere mixture is optimal by Proposition~\ref{prop:exit}.
\end{proof}

By Proposition~\ref{prop:local}, it suffices for Conjecture~\ref{conj:R2} to verify conditions (i)--(iii) at $R_{\mathrm e}$ and prove that the mixture is globally optimal on $(R_c,R_{\mathrm e}-\delta]$.

\section{Certified Computations}
\label{sec:cert}
Optimality requires stationarity on the support and a bound at every unused radius. Algorithms~1--3 in Appendix~\ref{app:cells} certify the radial bound using Arb within FLINT~\cite{arb,flint,johansson2018} and explicit integral tails (Lemma~\ref{lem:tails}). Lemmas~\ref{lem:sound} and~\ref{lem:semi} cover both support endpoints, including a vanishing slope. Algorithm~4 also encloses the two-ring stationary point before testing the moving inner radius (Lemma~\ref{lem:ringkkt}). The archived checker~\cite{certificates} verifies the cell logic in Lean~4 and mathlib~\cite{lean4,mathlib}; validation of the numerical integrals relies on ball arithmetic and the tail bounds.

\subsection{Results}

\begin{figure}[t]
\centering
\includegraphics[width=\columnwidth]{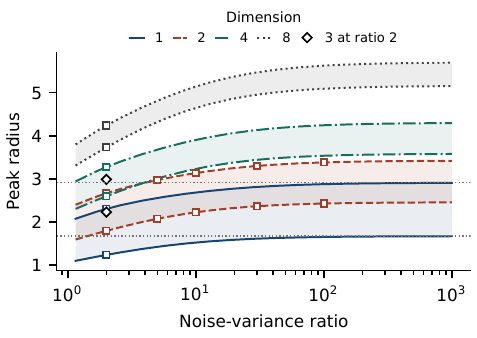}
\caption{Regimes for $n\in\{1,2,4,8\}$ as functions of $\vE$. Below the lower curve of each pair, $R\le R_c$ and the sphere is optimal (Theorem~\ref{thm:shell}). In the shaded band $(R_c,R_{\mathrm e}]$, the zero--sphere mixture is optimal near $R_c$ (Theorem~\ref{thm:mix}), and its first interval of optimality ends no later than $R_{\mathrm e}$ (Proposition~\ref{prop:exit}). At the certified pairs (squares; the diamonds mark $(3,2)$), it is optimal on the whole band and at no radius in $(R_{\mathrm e},\Rmx]$ (Theorem~\ref{thm:exact}). Horizontal dotted lines: the scalar point-to-point binary threshold ($1.6659$, rounded~\cite[Remark~2]{dytso2019}) and the numerical three-to-four-point threshold ($2.9075$~\cite[footnote~2]{barletta2026}). The $n=1$ curves approach these levels numerically as $\vE$ grows. Curves are floating-point values.}
\label{fig:phase}
\end{figure}

We certify the mixture regime for nine pairs $(n,\vE)$. For $n=2$, which corresponds to a complex baseband symbol, we take $\vE\in\{2,5,10,30,100\}$, i.e., an eavesdropper whose SNR is $3$, $7$, $10$, $14.8$, and $20$~dB below that of the legitimate receiver. For $\vE=2$ we add $n\in\{1,3,4,8\}$: the scalar channel, an odd dimension, and two and four complex symbols under a joint amplitude constraint. Fig.~\ref{fig:phase} locates these certified cases within the numerical regime diagram.

\begin{table*}[t]
\centering
\caption{Certified mixture regimes (Theorems~\ref{thm:cert} and~\ref{thm:exact}). The zero--sphere mixture is the capacity-achieving input for $R\in(R_c,\Rlo]$, no zero--sphere mixture is optimal for $R\in[\Rhi,\Rmx]$, where $\Rhi=\Rlo+10^{-4}$, and $R_2=R_{\mathrm e}$ lies in the stated bracket. The last column gives the peak SNR $R^2/n$ at $R_c$ and at $R_{\mathrm e}$}
\label{tab:regimes}
\footnotesize
\setlength{\tabcolsep}{4pt}
\begin{tabular}{cccccc}
\toprule
$(n,\vE)$ & $R_c$ & $\Rlo$ & $\Rmx$ & $R_2=R_{\mathrm e}\in$ & peak SNR (dB)\\
\midrule
$(1,2)$ & $[1.23118333,1.23118335]$ & $2.3009$ & $2.6$ & $[2.3009933516,2.3009933518]$ & 1.81--7.24\\
$(2,2)$ & $[1.79003756,1.79003758]$ & $2.6636$ & $2.8$ & $[2.6636928911,2.6636928913]$ & 2.05--5.50\\
$(2,5)$ & $[2.06959527,2.06959529]$ & $2.9698$ & $3.27$ & $[2.9698976589,2.9698976591]$ & 3.31--6.44\\
$(2,10)$ & $[2.22129680,2.22129687]$ & $3.1320$ & $3.43$ & $[3.1320729420,3.1320729422]$ & 3.92--6.91\\
$(2,30)$ & $[2.36149255,2.36149257]$ & $3.2973$ & $3.6$ & $[3.2973438222,3.2973438224]$ & 4.45--7.35\\
$(2,100)$ & $[2.42364550,2.42364557]$ & $3.3788$ & $3.68$ & $[3.3788446543,3.3788446545]$ & 4.68--7.57\\
$(3,2)$ & $[2.22570622,2.22570624]$ & $2.9832$ & $3.25$ & $[2.9832284728,2.9832284730]$ & 2.18--4.72\\
$(4,2)$ & $[2.59381351,2.59381359]$ & $3.2720$ & $3.5$ & $[3.2720774793,3.2720774796]$ & 2.26--4.28\\
$(8,2)$ & $[3.72787804,3.72787806]$ & $4.2372$ & $4.45$ & $[4.23729097938,4.23729097977]$ & 2.40--3.51\\
\bottomrule
\end{tabular}
\end{table*}

\begin{theorem}\label{thm:cert}
Let $(n,\vE)$ be one of the nine pairs of Table~\ref{tab:regimes}, with $R_c$, $\Rlo$, $\Rhi$, and $\Rmx$ as stated there. Then $R_c$ lies in the stated bracket, and:
\begin{enumerate}
\item[(i)] for every $R\in(R_c,\Rlo]$, the capacity-achieving input is $P_{\lam^*(R)}$;
\item[(ii)] for every $R\in[\Rhi,\Rmx]$, $\Phi'_{\lam^*(R)}(0)>0$, so the capacity-achieving input is not a zero--sphere mixture;
\item[(iii)] for $n\ge2$, the map $r\mapsto F(U_r)$ is increasing on $[0,\Rlo]$; hence, for $R\le\Rlo$, $U_R$ is the best input of constant modulus, i.e., the best input supported on a single sphere of radius $r\le R$. For $(n,\vE)=(1,2)$, the map is increasing on $[0,1.4369]$ and decreasing on $[1.4601,\Rlo]$, and $\max_{r\le\Rlo}F(U_r)\le0.23572$ bits.
\end{enumerate}
The values in Table~\ref{tab:values} are certified.
\end{theorem}

\begin{table*}[t]
\centering
\caption{Certified secrecy gains. The relative gain is with respect to $F(U_R)$, which for $n\ge2$ and $R\le\Rlo$ is the best constant-modulus rate by Theorem~\ref{thm:cert}(iii). For $(1,2)$, the gain over the best antipodal binary input $\{\pm r\}$, $r\le R$, is at least $34.00\%$}
\label{tab:values}
\small
\begin{tabular}{ccccc}
\toprule
$(n,\vE)$ & $R$ & $\lam^*(R)$ & $(C_s(R)-F(U_R))/\ln 2$ (bits/use) & relative gain\\
\midrule
$(1,2)$ & $2.3009$ & $[0.4107024,0.4107025]$ & $[0.1680454,0.1680455]$ & $113.67\%$\\
$(2,2)$ & $2.4$ & $[0.1715154,0.1715155]$ & $[0.0393313,0.0393314]$ & $7.20\%$\\
$(2,2)$ & $2.6636$ & $[0.2014442,0.2014443]$ & $[0.0676223,0.0676224]$ & $12.25\%$\\
$(2,5)$ & $2.9698$ & $[0.1656154,0.1656155]$ & $[0.0952569,0.0952570]$ & $7.76\%$\\
$(2,10)$ & $3.1320$ & $[0.1381973,0.1381974]$ & $[0.0892782,0.0892783]$ & $5.46\%$\\
$(2,30)$ & $3.2973$ & $[0.1106007,0.1106008]$ & $[0.0763993,0.0763994]$ & $3.73\%$\\
$(2,100)$ & $3.3788$ & $[0.0980658,0.0980659]$ & $[0.0693424,0.0693425]$ & $3.09\%$\\
$(3,2)$ & $2.9832$ & $[0.1087746,0.1087747]$ & $[0.0335010,0.0335011]$ & $3.79\%$\\
$(4,2)$ & $3.2720$ & $[0.0623571,0.0623572]$ & $[0.0182894,0.0182895]$ & $1.53\%$\\
$(8,2)$ & $4.2372$ & $[0.0091802,0.0091803]$ & $[0.0024615,0.0024616]$ & $0.104\%$\\
\bottomrule
\end{tabular}
\end{table*}

\begin{proof}[Computer-assisted proof]
The brackets of $R_c$ follow from the signs of $\cH_0$ at their endpoints and Theorem~\ref{thm:shell}. Item~(i) combines three certificates (Table~\ref{tab:certs} in Appendix~\ref{app:param}): condition~\eqref{eq:gate} of Theorem~\ref{thm:mix} on cells covering $(R_c,a_0]$; Algorithm~1 on $[a_0,a_1]$; and, for six of the pairs, Algorithm~3 with the test of its Step~4 on $[a_1,\Rlo]$ (for $(8,2)$, the two algorithms alternate). Item~(ii) uses Algorithm~2. For $(2,2)$, for instance, the $142{,}701$ $s$-cells of Algorithm~1 are of types D ($43{,}075$), C ($2{,}666$), V ($59{,}062$), and I ($37{,}898$). For item~(iii), averaging any law on the sphere of radius $r$ over the orthogonal group yields $U_r$ and does not decrease $F$ by concavity (Step~2 of the proof of Lemma~\ref{lem:kkt}), so $U_r$ is the best law on that sphere. Write $f(r)=F(U_r)$. The I--MMSE relation gives an enclosure for $f'(r)/r$, extended continuously to $r=0$. For $n=1$, this normalized derivative is positive on $[0,a]$ and negative on $[b,\Rlo]$, with $a=1.43699766\ldots$ and $b=1.46003505\ldots$. Thus $f'(0)=0$ and $f'(r)>0$ for $0<r\le a$. The maximum over $[a,b]$ is bounded on $64$ cells covering $[a,b]$ by the value at the midpoint plus the enclosed slope times the half-width. The values in Table~\ref{tab:values} use brackets $[\lam_-,\lam_+]$ of $\lam^*$ of width $2\times10^{-10}$ and the concavity of $\lam\mapsto F(P_\lam)$: $F(P_{\lam_-})\le C_s\le F(P_{\lam_-})+\cH(\lam_-)(\lam_+-\lam_-)$.
\end{proof}

\begin{theorem}\label{thm:exact}
For each of the nine pairs of Table~\ref{tab:regimes}, the map $R\mapsto g(R)=\Phi'_{\lam^*(R)}(0)$ is negative on $(R_c,\Rlo]$, strictly increasing on $[\Rlo,\Rhi]$, and positive on $[\Rhi,\Rmx]$. Its unique zero in $(R_c,\Rmx]$ is $R_{\mathrm e}$, which lies in the bracket of Table~\ref{tab:regimes}, and $R_2=R_{\mathrm e}$. More precisely, for $R\in(R_c,\Rmx]$, a zero--sphere mixture achieves $C_s(R)$ if and only if $R\le R_{\mathrm e}$. In particular, Conjecture~\ref{conj:R2} holds for these pairs.
\end{theorem}
\begin{proof}[Computer-assisted proof]
On $(R_c,\Rlo]$, $g<0$: the cells of Algorithms~1 and~3 contain a D-cell or a C$_0$-cell at $s=0$ with $\Phi'_\lam(0)<0$ certified, and on the range of condition~\eqref{eq:gate}, $\Phi_{\lam^*}$ is strictly convex with $\Phi_{\lam^*}(0)=\Phi_{\lam^*}(R^2)$. On $[\Rhi,\Rmx]$, $g>0$ by Theorem~\ref{thm:cert}(ii). On $[\Rlo,\Rhi]$, the enclosure of~\eqref{eq:gprime} is positive (technical supplement, Appendix~\ref{app:cells}), so $g$ is strictly increasing and has exactly one zero, which is $R_{\mathrm e}$; certified signs of $g$ at the endpoints of the bracket in Table~\ref{tab:regimes} locate it. Algorithm~3 certifies the hypotheses of Lemma~\ref{lem:semi} on $[\Rlo,\Rhi]$, so $P_{\lam^*(R)}$ is optimal for $R\in[\Rlo,R_{\mathrm e}]$, and, with Theorem~\ref{thm:cert}(i), for all $R\in(R_c,R_{\mathrm e}]$. For $R\in(R_{\mathrm e},\Rmx]$, $g(R)>0$, and Proposition~\ref{prop:exit} excludes every zero--sphere mixture. Hence $R_2=R_{\mathrm e}$.
\end{proof}

In Table~\ref{tab:values} the $12.25\%$ gain over the best constant-modulus input at $(n,\vE)=(2,2)$ is for the continuous-phase mixture at $R=\Rlo=2.6636$. Across the five two-dimensional pairs the relative gains at their respective $\Rlo$ decrease as Eve becomes noisier, whereas the absolute gains are nonmonotone (about $0.0676$, $0.0953$, and $0.0693$ bits at $\vE=2,5,100$).

At $R=2.4$ and $\vE=2$, the mixture attains $C_s(2.4)/\ln2=0.5855$ bits per use (rounded from its enclosure), i.e., $87.5\%$ of the upper bound of Lemma~\ref{lem:bracket} ($0.669$ bits), compared with $81.6\%$ for the sphere.

The next theorem shows that the certificates extend to boxes of parameters, which can model an uncertain eavesdropper noise level.

\begin{theorem}\label{thm:cert2}
The following statements hold.
\begin{enumerate}
\item[(i)] For $n=2$ and every $(R,\vE)\in[2.4375,2.45]\times[5.1,5.2]$, the zero--sphere mixture with the individually optimized weight $\lam^*(R,\vE)$ achieves $C_s(R)$, and $[F(P_{0.05})-F(U_R)]/\ln2\ge0.00708$ bits per use.
\item[(ii)] The entries of Table~\ref{tab:rc} are roundings of certified brackets of width below $10^{-7}$.
\end{enumerate}
\end{theorem}
\begin{proof}[Computer-assisted proof]
(i) For $n=2$, $\cH(\lam,R)=\mathcal L(R^2/2)-\mathcal L(R^2/(2\vE))$ with $\mathcal L(a)=-a+\int_0^\infty e^{-u}(p_a(u)-1)\ln(\lam+(1-\lam)p_a(u))\,du$, where $p_a(u)=e^{-a}I_0(2\sqrt{au})$ is the ratio of the output densities of $U_R$ and $\delta_0$ at the corresponding noise, expressed in $u$. The bracket uses the mean-value form in both $R$ and $\vE$, with $\partial_{\vE}\cH=\frac{R^2}{2\vE^2}\mathcal L'(R^2/(2\vE))$; the KKT part uses Lemma~\ref{lem:sound} with $\vE$ as a ball. The gain bound follows from concavity: $F(P_{0.05})-F(U_R)\ge0.05\,\cH(0.05)$. (ii) Bisection with certified signs of $\cH_0$, using the general-$\nu$ tail bounds of Lemma~\ref{lem:tails}.
\end{proof}

At the four corners of the box in (i), the floating-point optimal mass lies between $0.093$ and $0.097$, and the gain of $P_{\lam^*}$ over $U_R$ between $0.020$ and $0.022$ bits; the certified bound at $\lam=0.05$ is therefore conservative.

\section{Splitting of the Origin}
\label{sec:ring}

\begin{figure*}[t]
\centering
\includegraphics[width=\textwidth]{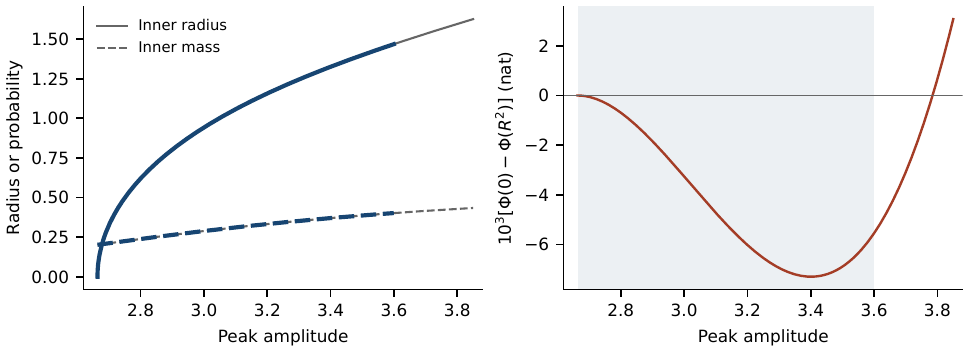}
\caption{Two-ring stationary branch for $(n,\vE)=(2,2)$. Left: inner radius and mass. Right: endpoint density excess $\Phi_P(0)-\Phi_P(R^2)$ along the same branch. The highlighted range in both panels is $[2.663692893,3.6]$, where $P=P^*$ is certified optimal. The apparent zero near $3.785$ lies outside this range. Curves are floating-point values.}
\label{fig:ring}
\end{figure*}

At $(n,\vE)=(2,2)$ the end of the mixture regime does more than exclude the old input: on an interval above the endpoint we can certify its replacement, illustrated in Fig.~\ref{fig:ring}. For $0<\mu<1$ and $0<\rho<R^2$ let
\begin{equation}
P_{\mu,\rho}=\mu\,U_{\sqrt\rho}+(1-\mu)\,U_R ,
\label{eq:ring}
\end{equation}
a sphere of radius $r=\sqrt\rho$ (a ring for $n=2$) together with the outer sphere; we call it a ring--sphere, or two-sphere, input. Write $q=\|y\|^2$, $u=q/(2v)$, and $\widetilde M_v(q)=M_v(u)$, where $M_v(u)=\mu e^{-a_1}\mathsf F_0(a_1u)+(1-\mu)e^{-a_2}\mathsf F_0(a_2u)$, $a_1=\rho/(2v)$, and $a_2=R^2/(2v)$. The output density is $\varphi_v(y)\widetilde M_v(q)$. Equation~\eqref{eq:Phi} and Lemma~\ref{lem:radial} use $\widetilde M_v$: at fixed $v$, $\partial_q=(2v)^{-1}\partial_u$ and $\partial_q^2=(2v)^{-2}\partial_u^2$. Since $M_v$ is a convex combination of the two sphere factors and $M_v\ge e^{-a_2}$, Lemma~\ref{lem:tails} bounds the $q$-derivatives of $\ln\widetilde M_v$ with $a=a_2$ and $c=R^2/(4v^2)$.

Stationarity. Along the family~\eqref{eq:ring}, $\partial_\mu F=\Phi(\rho)-\Phi(R^2)$ and $\partial_\rho F=\mu\,\Phi'(\rho)$, where $\Phi=\Phi_{P_{\mu,\rho}}$, by~\eqref{eq:klid}. An optimal input of the form~\eqref{eq:ring} therefore solves
\begin{equation}
f(\mu,\rho)=\big(\Phi(\rho)-\Phi(R^2),\ \Phi'(\rho)\big)=0 .
\label{eq:ringf}
\end{equation}
We enclose a solution by the parametric form of the Krawczyk test~\cite{krawczyk1969,moore1977,tucker2011,rump2010}. Write $[R_l,R_r]$ for the peak interval of one cell and $R_m=(R_l+R_r)/2$. Let $X=x_c+[-h,h]$ be a box in $(\mu,\rho)$, $A$ a nonsingular matrix, $J(X)$ an enclosure of the Jacobian of $f$ over $X$ and the $R$-cell, and $f_R$ an enclosure of $\partial_Rf(x_c,\cdot)$ over the $R$-cell. If, for the midpoint $R_m$,
\begin{equation}
\begin{gathered}K=x_c-Af(x_c,R_m)-Af_R(R-R_m),\\
K+(I-AJ(X))(X-x_c)\subset\operatorname{int}X\end{gathered}
\label{eq:krawczyk}
\end{equation}
for all $R$ in the cell, then for every such $R$ the system~\eqref{eq:ringf} has a unique solution $(\mu^*(R),\rho^*(R))\in X$. The entries of $J$ and $f_R$ involve derivatives of $M_v$ with respect to the weights and radii of its atoms, e.g., $\partial_\rho M_v=\frac{\mu}{2v}e^{-a_1}[u\mathsf F_1(a_1u)/\nu-\mathsf F_0(a_1u)]$, and are enclosed in the same way as $\Phi'$, with tail bounds that are linear in $u$.

\begin{lemma}\label{lem:ringkkt}
Let $(\mu^*,\rho^*)\in X$ solve~\eqref{eq:ringf}, $P^*=P_{\mu^*,\rho^*}$, and $G=\Phi_{P^*}-\Phi_{P^*}(R^2)$ (normalized at $R^2$, unlike in Lemma~\ref{lem:sound}). Let $0\le t_L\le\rho^*\le t_R<R^2$ and suppose that $G''<0$ on $[t_L,t_R]$; that the cells covering $[0,t_L]$ are of type I or V; that the cells covering $[t_R,t_k]$ are of type D, C, or V; and that the cells covering $[t_k,R^2]$ are of type I or V, with type I for every cell that reaches beyond $R_l^2$. Then $P^*$ achieves $C_s(R)$.
\end{lemma}
\begin{proof}
Since $f_1=0$, $G(\rho^*)=0$ and $F(P^*)=\mu^*\Phi(\rho^*)+(1-\mu^*)\Phi(R^2)=\Phi(R^2)$, so $G=\Phi_{P^*}-F(P^*)$. Since $f_2=0$, $G'(\rho^*)=0$, and $G''<0$ on $[t_L,t_R]$ gives $G\le G(\rho^*)=0$ there, with $G(t_L),G(t_R)\le0$. Backward induction from $t_L$ (an I-cell gives $G\le G(t_{i+1})$, a V-cell $G<0$) gives $G\le0$ on $[0,t_L]$. Forward induction from $t_R$ as in Lemma~\ref{lem:sound} gives $G\le0$ on $[t_R,t_k]$, and backward induction from $G(R^2)=0$ on $[t_k,R^2]$. Lemma~\ref{lem:kkt} applies.
\end{proof}

\begin{theorem}\label{thm:ring}
Let $(n,\vE)=(2,2)$. For every $R\in[2.663692893,3.6]$, the capacity-achieving input is the ring--sphere input $P_{\mu^*(R),\rho^*(R)}$ of~\eqref{eq:ring}, with $0<\rho^*(R)<R^2$. At $R=2.70$, $2.75$, $2.80$, $3.00$, $3.25$, and $3.50$, the pair $(\mu^*,r^*)$, with $r^*=\sqrt{\rho^*}$, equals $(0.21143,0.32643)$, $(0.22501,0.49838)$, $(0.23836,0.62047)$, $(0.28857,0.94231)$, $(0.34270,1.20260)$, and $(0.38686,1.39952)$, respectively, up to errors below $10^{-5}$.
\end{theorem}
\begin{proof}[Computer-assisted proof]
Algorithm~4 succeeds on $2{,}358$ $R$-cells covering $[2.663692893,3.6]$ with $2{,}015{,}878$ $s$-cells (Table~\ref{tab:certs}); the values at the six radii come from additional cells of width at most $10^{-6}$. The $R$-cell with left endpoint $R$ has width $\min\{4\times10^{-4},R-2.663692891216\}$, so that near $R_{\mathrm e}$ the box of $\rho$ stays positive; the first box is $\rho\in[3.9\times10^{-9},1.3\times10^{-8}]$ and the last, at $R=3.6$, is $\rho\in[2.1555,2.1569]$. Lemma~\ref{lem:ringkkt} gives optimality.
\end{proof}

Theorem~\ref{thm:ring} identifies the positive inner radius on $[2.663692893,3.6]$. Between the exact $R_{\mathrm e}$ and this left endpoint there is an unresolved interval shorter than $2\times10^{-9}$. No zero--sphere mixture is optimal there, by Theorem~\ref{thm:exact}, but we do not certify which input replaces it in that gap. Continuity of the inner radius down to zero and a square-root law are suggested by numerical continuation, not proved.

\section{Design Implications and Limits}\label{sec:design}
Suppose Eve's noise ratio is fixed for the duration of a codeword and belongs to a known interval with lower endpoint $v_{\min}>1$. For $v\ge v_{\min}$, Eve's observation is obtained by adding independent Gaussian noise to her observation at $v_{\min}$. Data processing therefore bounds the message leakage of any given code by its leakage at $v_{\min}$; Bob's channel is unchanged. This is the ordered-state case of a compound wiretap channel~\cite{liang2009,bjelakovic2013}.

For a fixed input $P$, the worst-state rate functional is $F_{v_{\min}}(P)$. The best constant-modulus benchmark also takes its smallest value at $v_{\min}$, since it maximizes nondecreasing functions of $v$. At peak $2.4$, the fixed-rate comparison thus favors the nominal nine-point input when $v_{\min}\in[1.5,5]$, by more than $0.02185$ bits per complex use if $v_{\min}\in[1.5,3]$. When $v_{\min}\ge6$ it favors the same eight phases without zero. The difference of the two rate functions need not be monotone: an endpoint comparison alone cannot establish the pointwise guarantee for a modulation fixed in advance and a rate chosen after the state is known. At $v=10$, for example, reducing the zero-symbol probability to $0.05$ restores a gain over every constant-modulus input (Section~\ref{sec:tolerance}). In contrast, Theorem~\ref{thm:cert2}(i) lets the optimal zero mass adapt to both peak and noise and compares it with the outer circle.

Announcing the zero-symbol positions would give Eve side information outside the model. Our comparison assumes a known Bob channel and a passive, degraded Eve; it concerns asymptotic input rates, not coding for states that vary within a block, finite-blocklength leakage, or packet-level energy savings. Operational security also depends on the leakage criterion and the side information available to Eve~\cite{bloch2021,boche2013}. An encoder must also realize the specified nonuniform probabilities.

\section{Conclusion}
Zero enters the optimal support just above the single-sphere threshold. We certify nine mixture endpoints and, for $(n,\vE)=(2,2)$, a subsequent two-ring regime. At $R=2.4$, the nominal nine-point input beats every constant-modulus law on $[1.5,5]$; for $\vE\ge6$ the same eight phases without zero do better. At $\vE=10$, a zero-symbol probability of $0.05$ restores the gain over the best constant-modulus law. The general validity of the endpoint criterion and continuous emergence of the inner ring remain open.

\makeatletter
\immediate\write\@auxout{\string\newlabel{last-equation}{{\arabic{equation}}{0}{}{}{}}}
\immediate\write\@auxout{\string\newlabel{last-lemma}{{\arabic{lemma}}{0}{}{}{}}}
\immediate\write\@auxout{\string\newlabel{last-theorem}{{\arabic{theorem}}{0}{}{}{}}}
\immediate\write\@auxout{\string\newlabel{last-proposition}{{\arabic{proposition}}{0}{}{}{}}}
\immediate\write\@auxout{\string\newlabel{last-corollary}{{\arabic{corollary}}{0}{}{}{}}}
\immediate\write\@auxout{\string\newlabel{last-table}{{\arabic{table}}{0}{}{}{}}}
\immediate\write\@auxout{\string\newlabel{last-figure}{{\arabic{figure}}{0}{}{}{}}}
\makeatother

\begin{thebibliography}{99}
\bibitem{wyner1975} A.~D. Wyner, ``The wire-tap channel,'' \emph{Bell Syst. Tech. J.}, vol.~54, no.~8, pp.~1355--1387, Oct. 1975.
\bibitem{leung1978} S.~K. Leung-Yan-Cheong and M.~E. Hellman, ``The Gaussian wire-tap channel,'' \emph{IEEE Trans. Inf. Theory}, vol.~24, no.~4, pp.~451--456, Jul. 1978.
\bibitem{bashar2012} S.~Bashar, Z.~Ding, and C.~Xiao, ``On secrecy rate analysis of MIMO wiretap channels driven by finite-alphabet input,'' \emph{IEEE Trans. Commun.}, vol.~60, no.~12, pp.~3816--3825, Dec. 2012.
\bibitem{shen2024} L.~Shen, Y.~Wu, P.~Yuan, C.~Xiao, X.-G. Xia, and W.~Zhang, ``Probabilistic shaped multilevel polar coding for wiretap channel,'' \emph{IEEE J. Sel. Areas Commun.}, vol.~43, no.~4, pp.~1074--1088, Apr. 2025.
\bibitem{mostafa2015} A.~Mostafa and L.~Lampe, ``Physical-layer security for MISO visible light communication channels,'' \emph{IEEE J. Sel. Areas Commun.}, vol.~33, no.~9, pp.~1806--1818, Sep. 2015.
\bibitem{pham2025} T.~V. Pham and S.~Ishihara, ``Practical design of probabilistic constellation shaping for enhancing performance of physical layer security in visible light communications,'' \emph{IEEE Trans. Commun.}, vol.~73, no.~8, pp.~6236--6250, Aug. 2025.
\bibitem{bloch2008} M.~Bloch, J.~Barros, M.~R.~D. Rodrigues, and S.~W. McLaughlin, ``Wireless information-theoretic security,'' \emph{IEEE Trans. Inf. Theory}, vol.~54, no.~6, pp.~2515--2534, Jun. 2008.
\bibitem{liang2009} Y.~Liang, G.~Kramer, H.~V. Poor, and S.~Shamai (Shitz), ``Compound wiretap channels,'' \emph{EURASIP J. Wireless Commun. Netw.}, vol.~2009, Art.~no.~142374, 2009.
\bibitem{bjelakovic2013} I.~Bjelakovi\'c, H.~Boche, and J.~Sommerfeld, ``Secrecy results for compound wiretap channels,'' \emph{Probl. Inf. Transm.}, vol.~49, no.~1, pp.~73--98, 2013.
\bibitem{ozel2015} O.~Ozel, E.~Ekrem, and S.~Ulukus, ``Gaussian wiretap channel with amplitude and variance constraints,'' \emph{IEEE Trans. Inf. Theory}, vol.~61, no.~10, pp.~5553--5563, Oct. 2015.
\bibitem{dytso2018wiretap} A.~Dytso, M.~Egan, S.~M. Perlaza, H.~V. Poor, and S.~Shamai (Shitz), ``Optimal inputs for some classes of degraded wiretap channels,'' in \emph{Proc. IEEE Inf. Theory Workshop (ITW)}, Guangzhou, China, 2018, pp.~1--5.
\bibitem{favano2023} A.~Favano, L.~Barletta, and A.~Dytso, ``Amplitude constrained vector Gaussian wiretap channel: Properties of the secrecy-capacity-achieving input distribution,'' \emph{Entropy}, vol.~25, no.~5, Art.~no.~741, 2023.
\bibitem{barletta2022} L.~Barletta and A.~Dytso, ``Amplitude-constrained Gaussian wiretap channel: Computation of the optimal input distribution,'' in \emph{Proc. IEEE Int. Mediterranean Conf. Commun. Netw. (MeditCom)}, Athens, Greece, Sep. 2022, pp.~106--111.
\bibitem{smith1971} J.~G. Smith, ``The information capacity of amplitude- and variance-constrained scalar Gaussian channels,'' \emph{Inf. Control}, vol.~18, no.~3, pp.~203--219, 1971.
\bibitem{shamai1995} S.~Shamai (Shitz) and I.~Bar-David, ``The capacity of average and peak-power-limited quadrature Gaussian channels,'' \emph{IEEE Trans. Inf. Theory}, vol.~41, no.~4, pp.~1060--1071, Jul. 1995.
\bibitem{sharma2010} N.~Sharma and S.~Shamai (Shitz), ``Transition points in the capacity-achieving distribution for the peak-power limited AWGN and free-space optical intensity channels,'' \emph{Probl. Inf. Transm.}, vol.~46, no.~4, pp.~283--299, 2010 (Russian original: \emph{Probl. Peredachi Inf.}, vol.~46, no.~4, pp.~14--32).
\bibitem{dytso2019} A.~Dytso, M.~Al, H.~V. Poor, and S.~Shamai (Shitz), ``On the capacity of the peak power constrained vector Gaussian channel: An estimation theoretic perspective,'' \emph{IEEE Trans. Inf. Theory}, vol.~65, no.~6, pp.~3907--3921, Jun. 2019.
\bibitem{guo2005} D.~Guo, S.~Shamai (Shitz), and S.~Verd\'u, ``Mutual information and minimum mean-square error in Gaussian channels,'' \emph{IEEE Trans. Inf. Theory}, vol.~51, no.~4, pp.~1261--1282, Apr. 2005.
\bibitem{bustin2009} R.~Bustin, R.~Liu, H.~V. Poor, and S.~Shamai (Shitz), ``An MMSE approach to the secrecy capacity of the MIMO Gaussian wiretap channel,'' \emph{EURASIP J. Wireless Commun. Netw.}, vol.~2009, Art.~no.~370970, 2009.
\bibitem{dlmf} F.~W.~J. Olver \emph{et al.}, Eds., \emph{NIST Digital Library of Mathematical Functions}, Release~1.2.4, Mar. 2025. [Online]. Available: https://dlmf.nist.gov/
\bibitem{verdu2010} S.~Verd\'u, ``Mismatched estimation and relative entropy,'' \emph{IEEE Trans. Inf. Theory}, vol.~56, no.~8, pp.~3712--3720, Aug. 2010.
\bibitem{arb} F.~Johansson, ``Arb: Efficient arbitrary-precision midpoint-radius interval arithmetic,'' \emph{IEEE Trans. Comput.}, vol.~66, no.~8, pp.~1281--1292, Aug. 2017.
\bibitem{flint} The FLINT team, \emph{FLINT: Fast Library for Number Theory}, version~3.6. Accessed: Nov. 2026. [Online]. Available: \url{https://flintlib.org}
\bibitem{johansson2018} F.~Johansson, ``Numerical integration in arbitrary-precision ball arithmetic,'' in \emph{Mathematical Software -- ICMS 2018}, ser. Lecture Notes in Computer Science, vol.~10931. Cham, Switzerland: Springer, 2018, pp.~255--263.
\bibitem{certificates} G.~Liu, ``Certificates, audit scripts, and Lean checker for `Zero--sphere mixtures and sphere optimality for the amplitude-constrained Gaussian wiretap channel','' Zenodo, version~1.0.0, 2026, doi:~10.5281/zenodo.24584843.
\bibitem{lean4} L.~de~Moura and S.~Ullrich, ``The Lean~4 theorem prover and programming language,'' in \emph{Automated Deduction -- CADE 28}, ser. Lecture Notes in Computer Science, vol.~12699. Cham, Switzerland: Springer, 2021, pp.~625--635.
\bibitem{mathlib} The mathlib Community, ``The Lean mathematical library,'' in \emph{Proc. 9th ACM SIGPLAN Int. Conf. Certified Programs and Proofs (CPP)}, New Orleans, LA, USA, 2020, pp.~367--381.
\bibitem{barletta2026} L.~Barletta and A.~Dytso, ``On the evolution of the capacity-achieving input support for the amplitude-constrained AWGN channel,'' 2026, arXiv:2609.10039.
\bibitem{krawczyk1969} R.~Krawczyk, ``Newton-Algorithmen zur Bestimmung von Nullstellen mit Fehlerschranken,'' \emph{Computing}, vol.~4, no.~3, pp.~187--201, 1969.
\bibitem{moore1977} R.~E. Moore, ``A test for existence of solutions to nonlinear systems,'' \emph{SIAM J. Numer. Anal.}, vol.~14, no.~4, pp.~611--615, 1977.
\bibitem{tucker2011} W.~Tucker, \emph{Validated Numerics: A Short Introduction to Rigorous Computations}. Princeton, NJ, USA: Princeton Univ. Press, 2011.
\bibitem{rump2010} S.~M. Rump, ``Verification methods: Rigorous results using floating-point arithmetic,'' \emph{Acta Numerica}, vol.~19, pp.~287--449, 2010.
\bibitem{bloch2021} M.~Bloch \emph{et al.}, ``An overview of information-theoretic security and privacy: Metrics, limits and applications,'' \emph{IEEE J. Sel. Areas Inf. Theory}, vol.~2, no.~1, pp.~5--22, Mar. 2021.
\bibitem{boche2013} H.~Boche and R.~F. Schaefer, ``Wiretap channels with side information---strong secrecy capacity and optimal transceiver design,'' \emph{IEEE Trans. Inf. Forensics Security}, vol.~8, no.~8, pp.~1397--1408, Aug. 2013.
\end{thebibliography}
\end{document}


\sloppy
\title{Technical Supplement to ``When Does a Zero Symbol Improve Secrecy? Optimal Signaling for Peak-Constrained Gaussian Wiretap Channels''}
\author{Gang~Liu, Guosheng~Xu, and~Guoai~Xu}
\maketitle
\raggedbottom
\setcounter{equation}{\getrefnumber{last-equation}}
\setcounter{lemma}{\getrefnumber{last-lemma}}
\setcounter{theorem}{\getrefnumber{last-theorem}}
\setcounter{proposition}{\getrefnumber{last-proposition}}
\setcounter{corollary}{\getrefnumber{last-corollary}}
\setcounter{table}{\getrefnumber{last-table}}
\setcounter{figure}{\getrefnumber{last-figure}}
\noindent This supplement supplies the detailed kernel and curvature proofs, global cell tests, run parameters, and the uncertainty-bound reproducibility check. Theorem, table and equation numbers continue those of the paper; bracketed citations refer to its bibliography.
\appendices
\section{Kernel Identities and the First Threshold}\label{app:shell}

\begin{proof}[Proof of Theorem~\ref{thm:shell}]
Step 1 (Bessel product). From~\cite{dlmf},
\begin{equation*}
\begin{aligned} I_\mu(z)&=\frac{(z/2)^\mu}{\Gamma(\mu+1)}\prod_k\Big(1+\frac{z^2}{j_{\mu,k}^2}\Big),\\
{}_0F_1(;\nu;x)&=\Gamma(\nu)x^{(1-\nu)/2}I_{\nu-1}(2\sqrt x),\end{aligned}
\end{equation*}
we get $L_v(q)=\prod_k(1+R^2q/(v^2j_k^2))$, and $\sum_kj_k^{-2}=1/(4\nu)=1/(2n)$. Therefore
\begin{equation*}
\begin{aligned}(\ln L_v)'(q)&=\sum_k(v^2j_k^2/R^2+q)^{-1}\\&=\int_0^\infty \Theta(v^2t/R^2)e^{-tq}\,dt .\end{aligned}
\end{equation*}

Step 2 (kernel representation). Since $\ln M_{0,v}=-R^2/(2v)+\ln L_v$, \eqref{eq:Phi} and Lemma~\ref{lem:radial} give
\begin{equation*}
\begin{aligned}\Phi_0'(s)&=(1-\vE^{-1})/2-\E(\ln L_1)'(Q_{n+2,1,s})\\&\quad+\E(\ln L_{\vE})'(Q_{n+2,\vE,s}).\end{aligned}
\end{equation*}
With $\E e^{-tQ_{n+2,v,s}}=(1+2vt)^{-\nu-1}e^{-st/(1+2vt)}$ and Fubini's theorem,
\begin{equation*}
\begin{aligned}&\E(\ln L_v)'(Q_{n+2,v,s})\\&=\int_0^\infty\Theta(v^2t/R^2)(1+2vt)^{-\nu-1}e^{-st/(1+2vt)}dt .\end{aligned}
\end{equation*}
The substitution $u=t/(1+2vt)$ maps $(0,\infty)$ onto $(0,\frac1{2v})$, with $t=u/(1-2vu)$, $dt=(1-2vu)^{-2}du$, and $1+2vt=(1-2vu)^{-1}$; thus $(1+2vt)^{-\nu-1}dt=(1-2vu)^{\nu-1}du$, and the integral equals $\int_0^{1/2}B_v(u)e^{-us}du$. This proves the first identity in~\eqref{eq:poskernel}; differentiation under the integral gives the second. The integrals converge absolutely: for $\nu\ge1$, $0\le B_v(u)\le \Theta(u/R^2)$ and $\int_0^\infty \Theta(u/R^2)du=R^2\sum_kj_k^{-2}<\infty$; for $\nu=\frac12$, $0\le B_v(u)\le R/(2v\sqrt{\pi u})$ by~\eqref{eq:psi} below.

Step 3 (positivity). For $\frac1{2\vE}\le u<\frac12$, $B_{\vE}(u)=0<B_1(u)$. Let $0<u<\frac1{2\vE}$ and $\tau_v=v^2u/(R^2(1-2vu))$; then $\tau_{\vE}>\tau_1$ because $\frac{\vE^2u}{1-2\vE u}>\frac{u}{1-2u}$, and $\Theta$ is strictly decreasing. If $\nu\ge1$, then $1-2u>1-2\vE u>0$ gives $(1-2u)^{\nu-1}\ge(1-2\vE u)^{\nu-1}$, hence $B_1(u)>B_{\vE}(u)$. If $\nu=\frac12$, then $j_k=(k-\frac12)\pi$, so $\Theta(t)=\sum_{k\ge1}e^{-(k-\frac12)^2\pi^2t}=\frac12\theta_2(0\,|\,i\pi t)$. Jacobi's imaginary transformation~\cite[\S20.7(viii)]{dlmf}, equivalently Poisson summation, followed by the product formula for $\theta_4$~\cite[\S20.5(i)]{dlmf} gives
\begin{equation}
\begin{aligned}\vartheta(t)&:=\sqrt t\,\Theta(t)=\frac1{2\sqrt\pi}\sum_{m\in\mathbb Z}(-1)^me^{-m^2/t}\\
 &=\frac1{2\sqrt\pi}\prod_{k\ge1}(1-q^{2k})(1-q^{2k-1})^2,\quad q=e^{-1/t}.\end{aligned}
\label{eq:psi}
\end{equation}
Each factor decreases in $q\in(0,1)$, and $q$ increases in $t$, so $\vartheta$ is strictly decreasing with $\vartheta(0+)=\frac1{2\sqrt\pi}$. Since $(1-2vu)^{-1/2}=R\sqrt{\tau_v}/(v\sqrt u)$, we have $B_v(u)=R\,\vartheta(\tau_v)/(v\sqrt u)$, and therefore $B_1(u)/B_{\vE}(u)=\vE\,\vartheta(\tau_1)/\vartheta(\tau_{\vE})>\vE>1$. Thus $\Phi_0''>0$ for every $n\ge1$, and $\Phi_0''$ is decreasing because $e^{-us}$ is.

Step 4 (optimality). By strict convexity, $\max_{[0,R^2]}\Phi_0\in\{\Phi_0(0),\Phi_0(R^2)\}$, and $\Phi_0(R^2)=F(U_R)$ by symmetry. Therefore the condition of Lemma~\ref{lem:kkt} holds for $U_R$ if and only if $\Phi_0(0)\le\Phi_0(R^2)$, i.e., $\cH_0(R)\le0$.

Step 5 (uniqueness of $R_c$). Let $r_\nu=I_\nu/I_{\nu-1}$. The posterior mean of $X$ given $Y_v=y$ under the prior $U_R$ is
\begin{equation*}
\hat x_v(y)=R\,r_\nu(R\|y\|/v)\,\frac{y}{\|y\|},
\end{equation*}
and the relative de Bruijn identity~\cite{verdu2010} gives
\begin{equation*}
-\partial_vD(W_v(\cdot|x)\|f_{U_R,v})=\frac1{2v^2}\E_{Y_v|X=x}\|x-\hat x_v(Y_v)\|^2,
\end{equation*}
the boundary terms vanishing by Gaussian tails. For $x=0$ the error equals $\E\|\hat x_v\|^2$; for $\|x\|=R$ it equals, by rotation invariance, the MMSE $R^2-\E\|\hat x_v\|^2$ of the prior $U_R$. Integrating over $v\in[1,\vE]$ yields the normalized form of the threshold function of~\cite{favano2023}, whose monotonicity in $R$ is also noted in~\cite[Remark~2]{favano2023}; this gives~\eqref{eq:threshold}.
The function $r_\nu$ is increasing; its derivative is the variance of the direction cosine under an exponentially tilted uniform law on the sphere. Hence the first expectation is strictly increasing in $R$; the second is non-decreasing by the stochastic monotonicity of the non-central $\chi^2$ law in its non-centrality parameter and the monotonicity of $r_\nu$. The integrand is continuous and bounded, and $2\cH_0(R)/R^2\to\mp(1-\vE^{-1})$ as $R\downarrow0$ and $R\to\infty$. Hence $2\cH_0(R)/R^2$ is continuous and strictly increasing, and it has exactly one zero.
\end{proof}

\begin{proof}[Proof of Corollary~\ref{cor:conj}]
By scaling, take $\sigma_1=1$ and $\sigma_2^2=\vE$, let $\tau=\vE-1$, and write $\mathcal G=G_{1,\sqrt{\vE},R,n}$. In our notation, \cite[Eqs.~(34),(35),(39)]{favano2023} define $\mathcal M_v(y)=\frac1v(\frac Ry\,r_\nu(\frac{Ry}v)-1)$ and $\mathcal G(y)=\E\,\mathcal M_{\vE}(\|ye_1+W\|)-\mathcal M_1(y)$ with $W\sim\mathcal N(0,\tau I_{n+2})$. Since $(\ln L_v)'(q)=\frac{R}{2v\sqrt q}r_\nu(\frac{R\sqrt q}v)$, Step~1 of the proof of Theorem~\ref{thm:shell} gives $\mathcal M_v(y)=-\frac1v+2\int_0^\infty \Theta(v^2t/R^2)e^{-ty^2}dt$. The Laplace transform of $\|ye_1+W\|^2$ and the substitution $u=t/(1+2\tau t)$ give
\begin{equation*}
\begin{aligned}\mathcal G(y)&=1-\vE^{-1}-2\int_0^\infty e^{-uy^2}\Delta(u)\,du,\\
\Delta(u)&=\Theta(u/R^2)-D(u),\\
D(u)&=\mathbf1_{\{u<1/(2\tau)\}}(1-2\tau u)^{\nu-1}\Theta\!\left(\frac{\vE^2u}{R^2(1-2\tau u)}\right).\end{aligned}
\end{equation*}
For $\nu\ge1$, $\Delta>0$ as in Step~3. For $\nu=\frac12$, \eqref{eq:psi} gives $\Delta(u)=\frac{R}{\sqrt u}[\vartheta(w_1)-\vartheta(w_2)/\vE]$ for $u<\frac1{2\tau}$, with $w_1=u/R^2<w_2=\vE^2u/(R^2(1-2\tau u))$, which is positive because $\vartheta$ is decreasing. In both cases $\Delta\le\Theta(\cdot/R^2)$ is integrable, so $\mathcal G$ is strictly increasing in $y^2$, with limit $1-\vE^{-1}>0$.
\end{proof}

\section{Perturbation of the Two Curvatures}\label{app:curv}

\begin{proof}[Proof of Lemma~\ref{lem:radcurv}]
Write $M_{\lam,v}=M_{0,v}(1-\lam+\lam\bb_v)$ and $\ell_{\lam,v}=\ln(1-\lam+\lam\bb_v)$. Direct differentiation gives
\begin{equation*}
0\le\ell_{\lam,v}''=\frac{\lam[(1-\lam)\bb_v''+\lam(\bb_v\bb_v''-\bb_v'^2)]}{(1-\lam+\lam\bb_v)^2}
\le\frac{\lam\bb_v''}{1-\lam},
\end{equation*}
by log-convexity and $1-\lam+\lam\bb_v\ge1-\lam$. By~\eqref{eq:Phi} and Lemma~\ref{lem:radial},
\begin{equation*}
\begin{aligned}\Phi_\lam''(s)&=\Phi_0''(s)-\E\ell_{\lam,1}''(Q_{n+4,1,s})\\&\quad+\E\ell_{\lam,\vE}''(Q_{n+4,\vE,s}).\end{aligned}
\end{equation*}
The last term is nonnegative. The variable $Q_{n+4,1,s}$ stochastically dominates $\|Z_{n+4}\|^2$ and $\bb_1''$ is decreasing, so the middle term is at least $-\frac\lam{1-\lam}A_R$. Finally, $\Phi_0''(s)\ge\Phi_0''(R^2)=m_R$ by monotonicity.
\end{proof}

\begin{proof}[Proof of Lemma~\ref{lem:Kvar}]
Step 1 (first equality). Since $h(Y_v|X)$ does not depend on the input, $F(P_\lam)=h(Y_1)-h(Y_{\vE})+\text{const}$. The density $f_{P_\lam,v}$ is affine in $\lam$, so $\partial_\lam^2h(Y_v)=-\int(f_{\delta_0,v}-f_{U_R,v})^2/f_{P_\lam,v}=-\E\,\psi_v^2$.

Step 2 (second equality). Under the coupling $Y_{\vE}=Y_1+\sqrt{\tau}Z'$, $\tau=\vE-1$, with $Z'$ independent of $Y_1$, every output density at noise $\vE$ is the Gaussian smoothing of the corresponding density at noise $1$. Hence $\psi_{\vE}(Y_{\vE})=\E[\psi_1(Y_1)|Y_{\vE}]$, and $\E\psi_1^2-\E\psi_{\vE}^2$ is the expected conditional variance.

Step 3 (positivity). Suppose that the conditional variance vanishes. Then $\psi_1(Y_1)=\phi(Y_1+\sqrt\tau Z')$ a.s.\ for some measurable $\phi$. Conditioning on $Y_1=y$, the right-hand side is a.s.\ constant in $Z'$ for almost every $y$; since $Z'$ has a positive density on $\mathbb R^n$, $\phi$ is a.e.\ equal to a constant $c(y)$, which is therefore the same for all such $y$. Thus $\psi_1$ is a.e.\ constant, hence zero because $\E\psi_1(Y_1)=0$, so $\delta_0$ and $U_R$ would have equal Gaussian convolutions. This is impossible for $R>0$, because Gaussian characteristic functions do not vanish.

Step 4 (perturbation bound). With $\beta_v=\bb_v-1\ge-1$, $f_{P_\lam,v}=f_{U_R,v}(1+\lam\beta_v)$ and $\E\psi_v^2=\E_{f_{U_R,v}}[\beta_v^2/(1+\lam\beta_v)]$, where $\E_f$ denotes expectation over $Y_v$ with density $f$. Then $\E\psi_v^2-\E_{f_{U_R,v}}\beta_v^2=-\lam\E_{f_{U_R,v}}[\beta_v^3/(1+\lam\beta_v)]$, whose absolute value is at most $\frac{\lam}{1-\lam}\max\{1,e^{R^2/(2v)}-1\}\chi^2(f_{\delta_0,v}\|f_{U_R,v})$ by $1+\lam\beta_v\ge1-\lam$ and $|\beta_v|\le\max\{1,e^{R^2/(2v)}-1\}$.
\end{proof}

\section{Certificate Acceptance Tests}\label{app:cells}

\subsection{Setting and Rigor}

For fixed $(n,\vE)$, every quantity in Sections~\ref{sec:shell}--\ref{sec:exit} is an expectation of a function of $u=\|Y\|^2/(2v)$, which under the zero input is $\mathrm{Gamma}(\nu,1)$ and under $W_v(\cdot|\sqrt se_1)$ has density
\begin{equation*}
e^{-u-z}\,\frac{u^{\nu-1}}{\Gamma(\nu)}\,{}_0F_1(;\nu;zu),\qquad z=\frac{s}{2v}.
\end{equation*}
We enclose these one-dimensional integrals on $[0,\ubar]$ with the ball-arithmetic integrator of Arb~\cite{arb,johansson2018} at $100$ bits of precision (FLINT~3.6~\cite{flint} through python-flint~0.9.0), and add explicit bounds for the integrals over $(\ubar,\infty)$ (Lemma~\ref{lem:tails}). The specialized two-dimensional routine \literal{core.py} integrates in $u$ up to $\ubar=160$. The general routine \literal{core\_nu.py}, also used for the two-dimensional transversality and two-ring certificates, takes $\ubar=169$ and integrates in $t=\sqrt u$ up to $13$. This substitution makes the integrands analytic at the origin even for odd $n$, where the densities contain $u^{-1/2}$.

Ball integration~\cite{johansson2018} checks analyticity on complex neighborhoods; a potential logarithmic branch cut or a denominator containing zero forces subdivision. The routines reject nonfinite enclosures or imaginary parts not containing zero. Proposals may be floating point, but all acceptance tests use interval inequalities. The guarantee is conditional on the implemented integrands, tail inequalities, and ball-arithmetic library. The archive's Lean checker~\cite{lean4,mathlib,certificates} verifies cell and coverage logic from recorded bounds; it does not verify the quadrature library or the new uncertainty calculation in Theorem~\ref{thm:robust}.

\begin{lemma}\label{lem:tails}
Let $a=R^2/(2v)$, $c=R^2/(4v^2)$, $z=s/(2v)$, and $q=2vu$. For $\lam\in[0,1)$ and $u\ge0$: $-a\le\ln M_{\lam,v}\le u+a$; $0\le(\ln M_{\lam,v})'\le c/\nu$ and $|(\ln M_{\lam,v})''|\le c^2/\nu^2$ (derivatives in $q$); and ${}_0F_1(;k;zu)\le e^{u/2+2z}$ for $k\ge\frac12$. For $n=2$, truncation at $\ubar$ incurs errors of at most $2e^{a-\ubar/2}(\ubar+2+a)+e^{-\ubar}(\ubar+1+a)$ for $\cH$ and $F$; $2e^{z-\ubar/2}(\ubar+2+a)+e^{-\ubar}(\ubar+1+a)$ for $\Phi_\lam(s)-\Phi_\lam(0)$; $c\,e^{z-\ubar/2}(2\ubar+4)$ for $\Phi_\lam'(s)$; and $c^2e^{z-\ubar/2}(\ubar^2+4\ubar+8)$ for $\Phi_\lam''(s)$.

For general $\nu=n/2$ and $\ubar\ge1$, let $\Pi_k(\ubar,r)=e^{-r\ubar}\sum_{j=0}^{\kappa}\frac{\kappa!}{(\kappa-j)!}\ubar^{\,\kappa-j}r^{-j-1}$ with $\kappa=\max\{\lceil k\rceil,0\}$; this is $\int_{\ubar}^\infty u^{\kappa}e^{-ru}du\ge\int_{\ubar}^\infty u^ke^{-ru}du$. The corresponding tail bounds for~\eqref{eq:consts} at noise $v$ are given below.
Write $P_k(r)=\Pi_k(\ubar,r)$ and $H(r)=P_\nu(r)/2+2aP_{\nu-1}(r)$. In order, bounds for $\cH_0$, the $\chi^2$ terms of $\cK_R,T_R$, $m_R$, and $A_R$ (last one at $v=1$) are
\begin{align*}
&[e^aH(1/2)+H(1)]/\Gamma(\nu),\\
&e^aP_{\nu-1}(1)/\Gamma(\nu),\\
&c^2e^aP_{\nu+1}(1/2)/[\nu^2\Gamma(\nu+2)],\\
&e^a[2c^2/\nu^2+c^2/(\nu(\nu+1))]P_{\nu+1}(1)/\Gamma(\nu+2).
\end{align*}
For instance, the tail of the integral for $\Phi_\lam'(s)$ is at most $\frac{c}{\nu}\,e^{z}\,\Pi_\nu(\ubar,\frac12)/\Gamma(\nu+1)$, because the density of $u$ under $Q_{n+2,v,s}$ is at most $u^{\nu}e^{-u/2+z}/\Gamma(\nu+1)$ and $0\le(\ln M_{\lam,v})'\le c/\nu$. The tails of $\cH$, $F$, $\Phi_\lam(s)-\Phi_\lam(0)$, and $\Phi_\lam''(s)$ for $n\ne2$ are bounded in the same way, with $e^{z}$ in place of $e^{a}$ for the densities at $s$.
\end{lemma}
\begin{proof}
We have ${}_0F_1(;k;x)\le{}_0F_1(;\frac12;x)=\cosh(2\sqrt x)\le e^{2\sqrt x}$ for $k\ge\frac12$, and $2\sqrt{zu}\le u/2+2z$. Since ${}_0F_1\ge1$, $M_{\lam,v}\ge e^{-a}$ and $M_{\lam,v}\le\max\{1,e^{u/2+a}\}$. With $L_v'=\frac c\nu{}_0F_1(;\nu+1;\cdot)$, $L_v''=\frac{c^2}{\nu(\nu+1)}{}_0F_1(;\nu+2;\cdot)$ and ${}_0F_1(;b+1;x)\le{}_0F_1(;b;x)$, we get $0\le M'/M\le c/\nu$ and $0\le M''/M\le c^2/\nu^2$. For $n=2$, the density of $u$ under $Q_{2+2k,v,s}$ is $e^{-u-z}\frac{u^k}{k!}{}_0F_1(;k+1;zu)\le\frac{u^k}{k!}e^{-u/2+z}$; integrating the products of these bounds over $u>\ubar$ gives the stated tails. For general $\nu$, the zero-input density of $u$ is $u^{\nu-1}e^{-u}/\Gamma(\nu)$ and the density at $s=R^2$ entering $m_R$ is $e^{-u-a}\frac{u^{\nu+1}}{\Gamma(\nu+2)}{}_0F_1(;\nu+2;au)\le\frac{u^{\nu+1}}{\Gamma(\nu+2)}e^{-u/2+a}$. With $e^{-a}L_v\le e^{a+u/2}$, $0\le\ln L_v\le u/2+2a$, $0<1/L_v\le1$, $|(\ln L_v)''|\le c^2/\nu^2$, and $|\bb_1''|\le e^{a}(2c^2/\nu^2+c^2/(\nu(\nu+1)))$, the four bounds follow by integrating over $u>\ubar$.
\end{proof}

\subsection{Certificate of Optimality}

\begin{lemma}\label{lem:sound}
Let $G\in C^2[0,\shi]$, $0<\slo\le s_0\le\shi$, $G(0)=0$, and $G(s_0)=0$. Let $0=t_0<\dots<t_k<\dots<t_m=\shi$, and suppose that each cell $C_i=[t_i,t_{i+1}]$ is of one of the following types: (D) $G'<0$ on $C_i$; (C) $G''<0$ on $C_i$ and $G'(t_i)<0$; (I) $G'>0$ on $C_i$; (V) $t_i>0$ and $G<0$ on $C_i$. If the cells with $i<k$ are of type D, C, or V, the cells with $i\ge k$ are of type I or V, and every cell with $t_{i+1}>\slo$ is of type I, then $G\le0$ on $[0,s_0]$.
\end{lemma}
\begin{proof}
Left part. By induction on $i<k$, $G\le0$ on $[0,t_i]$ and $G(t_i)\le0$. On a D-cell or a C-cell, $G$ is decreasing (for C, $G'$ is decreasing and $G'(t_i)<0$), so $G\le G(t_i)\le0$ there; on a V-cell, $G<0$.
Right part. If $s_0\le t_k$, the left part already covers the physical interval. Otherwise start at the cell containing $s_0$ (choose the one on its left if $s_0$ is a grid endpoint). If $s_0$ is interior to that cell, its right endpoint exceeds $\slo$, so it is of type I. Its physical portion is bounded above by $G(s_0)=0$. If $s_0$ is a grid endpoint, the bound at that endpoint is known directly. Propagate backwards to $t_k$: on an I-cell the right endpoint bounds the cell from above, and on a V-cell $G<0$ throughout. This also covers $s_0=\slo=\shi$.
\end{proof}

In Lemma~\ref{lem:sound}, $s_0=R^2$ is known only up to the $R$-cell, which is why only the bounds $\slo\le s_0\le\shi$ enter. The Lean formalization in~\cite{certificates} shows that the requirement that cells reaching beyond $\slo$ be of type I is not needed for soundness: a V-cell cannot contain $s_0$, since $G(s_0)=0$. It is kept because it describes what the algorithm does. Algorithm~1 describes the certificate for one rational $R$-cell $[R_l,R_r]$ with midpoint $R_m$ and half-width $\delta$.

\begin{center}
\fbox{\begin{minipage}{0.93\linewidth}
Algorithm 1 (certificate of optimality on an $R$-cell).
\begin{enumerate}
\item Bracket. Propose $\lam_\pm=\hat\lam\pm(3|\hat\lam'|\delta+2\times10^{-9})$, where $\hat\lam$ and $\hat\lam'$ are floating-point values of $\lam^*(R_m)$ and of its derivative. Enclose $\cH(\lam_\pm,R_m)$ and $\partial_R\cH$ over $[R_l,R_r]\times[\lam_-,\lam_+]$. Accept if $\cH(\lam_-,R_m)-|\partial_R\cH|\delta>0>\cH(\lam_+,R_m)+|\partial_R\cH|\delta$; then $\lam^*(R)\in\Lambda:=[\lam_-,\lam_+]$ for all $R$ in the cell, by monotonicity in $\lam$. Otherwise halve the $R$-cell.
\item Split. Set $G=\Phi_\lam-\Phi_\lam(0)$, $\shi=R_r^2$, $\slo=R_l^2$, and choose the split point $t_k$ at the first floating-point sign change of $G'$ from negative to positive.
\item Cells. For each $s$-cell $C_i$, enclose $G$, $G'$ or $G''$ over $[R_l,R_r]\times\Lambda\times C_i$. Start from the two cells $[0,t_k]$ and $[t_k,\shi]$. For $i<k$ test D, then C, then V; for $i\ge k$ test I, then V; cells with $t_{i+1}>\slo$ must pass I. If no test passes, bisect $C_i$; if the bisection depth exceeds $20$, halve the $R$-cell.
\item Output. The bracket, the list of cells with their types and enclosures, and the rational endpoints. By Lemma~\ref{lem:sound}, $G\le0$ on $[0,R^2]$ for every $R$ in the cell and $\lam=\lam^*(R)$, so $P_{\lam^*(R)}$ is optimal by Lemma~\ref{lem:kkt}.
\end{enumerate}
\end{minipage}}
\end{center}

The scheme does not require convexity of $\Phi_\lam$, which, according to floating-point evaluations, fails near the origin for $(n,\vE)=(2,2)$ and $R\gtrsim2.48$, and similarly for the other pairs. Nor does it require $G'$ to change sign only once: V-cells certify $G<0$ irrespective of monotonicity, so Lemma~\ref{lem:sound} remains valid when $G$ has several critical points. The widths of the $R$-cells are proportional to the floating-point value of $|\Phi'_{\lam^*}(0)|$, which tends to zero at the end of the regime; all parameters are listed in Appendix~\ref{app:param}.

\subsection{Certificate of Non-Optimality}

\begin{center}
\fbox{\begin{minipage}{0.93\linewidth}
Algorithm 2 (certificate of non-optimality on an $R$-cell).
\begin{enumerate}
\item Obtain a bracket $\Lambda\ni\lam^*(R)$ as in Step~1 of Algorithm~1.
\item Enclose $\Phi'_\lam(0)$ by~\eqref{eq:dphi0} over $[R_l,R_r]\times\Lambda$. Accept if the enclosure is positive; otherwise halve the $R$-cell.
\item If accepted, no zero--sphere mixture achieves $C_s(R)$ for any $R$ in the cell, by Proposition~\ref{prop:exit}.
\end{enumerate}
\end{minipage}}
\end{center}

\subsection{Semi-Local Certificate at the End of the Regime}

Algorithms~1 and~2 cannot meet: Algorithm~1 needs $\Phi'_{\lam^*}(0)<0$ with a margin, because its first cell starts at $s=0$, and Algorithm~2 needs $\Phi'_{\lam^*}(0)>0$ with a margin. Both margins vanish at $R_{\mathrm e}$, which leaves a gap around $R_{\mathrm e}$ that no finite number of cells closes. The following variant of Lemma~\ref{lem:sound} does not require the sign of $G'(0)$ and closes this gap.

\begin{lemma}\label{lem:semi}
Let $[R_l,R_r]$ be an $R$-cell, $\Lambda\ni\lam^*(R)$ for all $R\in[R_l,R_r]$, and $G_{R}=\Phi_{\lam^*(R)}-\Phi_{\lam^*(R)}(0)$. Let $0=t_0<\dots<t_{k_0}<\dots<t_k<\dots<t_m=R_r^2$ with $t_{k_0}>0$, and suppose that, for every $R\in[R_l,R_r]$, the cells $C_i$ with $i<k_0$ are of type (C$_0$) $G_R''<0$ on $C_i$, the cells with $k_0\le i<k$ are of type D, C, or V, the cells with $i\ge k$ are of type I or V, and every cell with $t_{i+1}>R_l^2$ is of type I. Then, for every $R\in[R_l,R_r]$,
\begin{equation}
P_{\lam^*(R)}\text{ achieves }C_s(R)\quad\Longleftrightarrow\quad\Phi'_{\lam^*(R)}(0)\le0 .
\label{eq:semi}
\end{equation}
\end{lemma}
\begin{proof}
The implication ``$\Rightarrow$'' is Proposition~\ref{prop:exit}. Conversely, if $G_R'(0)=\Phi'_{\lam^*(R)}(0)\le0$, then $G_R''<0$ on $[0,t_{k_0}]$ gives $G_R'<0$ on $(0,t_{k_0}]$, so $G_R\le G_R(0)=0$ on $[0,t_{k_0}]$. The rest of the proof of Lemma~\ref{lem:sound} applies verbatim from $t_{k_0}$ on, with $s_0=R^2\in[R_l^2,R_r^2]$, and gives $G_R\le0$ on $[0,R^2]$. Since $\cH(\lam^*(R),R)=0$, Lemma~\ref{lem:kkt} shows that $P_{\lam^*(R)}$ is optimal.
\end{proof}

\begin{center}
\fbox{\begin{minipage}{0.93\linewidth}
Algorithm 3 (semi-local certificate on an $R$-cell).
\begin{enumerate}
\item Obtain a bracket $\Lambda$ as in Step~1 of Algorithm~1.
\item Fix $t_1>0$ and enclose $G''$ over $[R_l,R_r]\times\Lambda\times C$ on cells $C$ covering $[0,t_1]$, bisecting to depth at most $16$; accept if every enclosure is negative.
\item Run Steps~2--4 of Algorithm~1 on $[t_1,R_r^2]$.
\item Output. By Lemma~\ref{lem:semi}, \eqref{eq:semi} holds on the cell. Optimality on the whole cell follows if, in addition, $\Phi'_\lam(0)$ is enclosed by a negative ball over $[R_l,R_r]\times\Lambda$.
\end{enumerate}
\end{minipage}}
\end{center}

Step~2 succeeds because $\Phi_{\lam}''<0$ near the origin throughout the end of the regime, which is the loss of convexity noted after Algorithm~1; we use $t_1=0.05$ for $n\in\{1,2\}$, $t_1=1$ for $n=3$, $t_1=0.6$ for $n=4$, and $t_1=2$ for $n=8$. Applied to a gap cell $[\Rlo,\Rhi]$ of width $10^{-4}$ that contains $R_{\mathrm e}$, Algorithm~3 turns the inclusion $R_2\le R_{\mathrm e}$ into an equality (Theorem~\ref{thm:exact}). Applied with the additional test of Step~4 to wider cells, it also replaces Algorithm~1 near the end of the regime, where the cells of Algorithm~1 become narrow.

\subsection{\texorpdfstring{Transversality and Localization of $R_{\mathrm e}$}{Transversality and Localization of the End Point}}

On the gap cell, Lemma~\ref{lem:semi} reduces the question of optimality to the sign of $g(R)=\Phi'_{\lam^*(R)}(0)$. We certify that $g$ is strictly increasing there by enclosing its total derivative
\begin{equation}
g'(R)=\partial_R\Phi'_\lam(0)+\partial_\lam\Phi'_\lam(0)\,\frac{\partial_R\cH(\lam,R)}{\cK_\lam}\Big|_{\lam=\lam^*(R)}
\label{eq:gprime}
\end{equation}
over $[\Rlo,\Rhi]\times\Lambda$, where we used $\lam^{*\prime}=\partial_R\cH/\cK_\lam$. The partial derivatives in~\eqref{eq:gprime} are expectations of explicit functions of $u=\|Y\|^2/(2v)$, listed in Appendix~\ref{app:param}; they are enclosed by the quadrature above, with tail bounds obtained from explicit bounds on the integrands. For the nine gap cells, the enclosures of $g'$ are contained in $[0.080,0.197]$; in particular, $g'>0.080$. Together with the signs of $g$ certified outside the gap cell (Theorem~\ref{thm:exact}), $R_{\mathrm e}$ is therefore the unique zero of $g$ on the certified range, and certified signs of $g$ at rational points, each obtained from a bracket of $\lam^*$ of width at most $2\times10^{-9}$, locate it by bisection.

\subsection{Moving inner anchor}

\begin{center}
\fbox{\begin{minipage}{0.93\linewidth}
Algorithm 4 (certificate of a ring--sphere input on an $R$-cell).
\begin{enumerate}
\item Proposal. Solve~\eqref{eq:ringf} in floating point at $R_l$, $R_m$, $R_r$; let $x_c$ be the center of the hull of the three solutions, $h$ its half-widths times $1.6$ plus $10^{-3}$ times the widths, and $A$ the inverse of the floating-point Jacobian at $R_m$.
\item Existence. Accept if~\eqref{eq:krawczyk} holds; otherwise halve the $R$-cell.
\item KKT. With $(\mu,\rho)$ ranging over $X$, find an anchor $[t_L,t_R]\supset[\rho_-,\rho_+]$ on which $G''<0$ is certified on sub-cells (bisection to depth at most $10$), and certify the cells of Lemma~\ref{lem:ringkkt} on $[0,R_r^2]$, bisecting to depth at most $18$.
\end{enumerate}
\end{minipage}}
\end{center}

\section{Regularity}
\label{app:reg}

The reciprocal $\bb_ve^{-R^2/(2v)}=\prod_k(1+R^2q/(v^2j_k^2))^{-1}$ is the Laplace transform of a sum of independent exponential variables whose means sum to $R^2/(2nv^2)$; all its derivatives at $q=0$ are finite, using $\sum_kj_k^{-4}=1/[2n^2(n+2)]$. Fix a compact set $\mathcal C$ of parameters $(R,\vE)$ with $R>0$ and $\vE>1$, and $\eta\in(0,1)$.

Step 1 (bounds on the integrands). Let $p_v=e^{-a}L_v\ge e^{-a}$. For $(R,\vE)\in\mathcal C$, $\lam\in[0,1-\eta]$, and $q\ge0$, Lemma~\ref{lem:tails} gives $|\ln M_{\lam,v}(q)|\le a+q/(2v)$, $0\le(\ln M_{\lam,v})'\le c/\nu$, and $|(\ln M_{\lam,v})''|\le c^2/\nu^2$. Moreover, $|\partial_\lam\ln M_{\lam,v}|=|1-p_v|/M_{\lam,v}\le(1+p_v)/((1-\lam)p_v)\le(1+e^{a})/\eta$, and the score satisfies $|\psi_v|=|1-p_v|/M_{\lam,v}\le(1+e^{a})/\eta$. By Lemma~\ref{lem:b}, $0\le\bb_v''\le\bb_v''(0)<\infty$. The derivatives in $R$ and $\vE$ of these functions are bounded in the same way by polynomials in $q$, because they only involve ${}_0F_1(;k;\cdot)$ with $k\ge\nu$ and its ratios.

Step 2 (envelopes). By Step~1 of the proof of Lemma~\ref{lem:kkt}, every output density in the paper is bounded by $(2\pi v)^{-n/2}e^{-(\|y\|-R)_+^2/(2v)}$, uniformly on $\mathcal C$. Under $W_v(\cdot|x)$ with $\|x\|\le R$, the variable $\|Y\|^2$ has moments of all orders, bounded uniformly in $x$ and in $(R,\vE)\in\mathcal C$. Hence every integrand in~\eqref{eq:Phi}, \eqref{eq:H}, \eqref{eq:consts}, Lemma~\ref{lem:radial}, and Lemma~\ref{lem:Kvar}, together with its derivatives in $s$, $\lam$, $R$, and $\vE$, is dominated by a polynomial in $\|y\|^2$ times an integrable Gaussian envelope, uniformly on $\mathcal C\times[0,1-\eta]\times[0,R^2]$.

Step 3 (consequences). Dominated convergence justifies the interchanges of differentiation and integration in Lemma~\ref{lem:radial}, Theorem~\ref{thm:shell}, and Lemmas~\ref{lem:radcurv} and~\ref{lem:Kvar}. It also gives the joint continuity in $(\lam,R,\vE,s)$ of $\Phi_\lam$ and its first two derivatives in $s$, including the right derivatives at $s=0$, of $\cH$, and of $\cK_\lam$, and the same holds for the inputs~\eqref{eq:ring} in $(\mu,\rho,R,s)$. In particular, $m_R=\Phi_0''(R^2)$, $A_R$, $\cK_R$, and $T_R$ are continuous in $R$, which is what Step~3 of the proof of Theorem~\ref{thm:mix} uses.

\section{Numerical and Certification Parameters}
\label{app:param}

\begin{table*}[t]
\centering
\caption{Summary of the certificates behind Theorems~\ref{thm:cert} and~\ref{thm:exact}: ranges of $R$ and numbers of $R$-cells (for Algorithms~1 and~3 also of $s$-cells). Algorithm~3 includes the gap cell $[\Rlo,\Rhi]$; on its other cells, $\Phi'_\lam(0)<0$ is certified on the stated number of sub-cells. For $(8,2)$, Algorithm~3 also covers $[4.1829,4.1859]$ inside the range of Algorithm~1. The baseline is Theorem~\ref{thm:cert}(iii). The transversality certificate uses one cell per pair. The original certificate suite took about $350$ CPU hours, $325$ of them for Theorem~\ref{thm:ring} beyond $R=2.68$}
\footnotesize
\setlength{\tabcolsep}{2.4pt}
\label{tab:certs}
\begin{tabular}{llllll}
\toprule
$(n,\vE)$ & \eqref{eq:gate} & Algorithm~1 & Algorithm~3 & Algorithm~2 & baseline\\
\midrule
$(1,2)$ & $[R_c,1.28]$: $245$ & $[1.28,2.2932]$: $492/120{,}998$ & $[2.2932,2.3010]$: $37/16{,}754$; $172$ & $[2.3010,2.6]$: $541$ & $1242$\\
$(2,2)$ & $[R_c,1.82]$: $150$ & $[1.82,2.6636]$: $494/142{,}701$ & $[2.6636,2.6637]$: $1/310$ & $[2.6637,2.8]$: $429$ & $1631$\\
$(2,5)$ & $[R_c,2.11]$: $203$ & $[2.11,2.955]$: $237/33{,}161$ & $[2.955,2.9699]$: $38/7{,}096$; $116$ & $[2.9699,3.27]$: $348$ & $1485$\\
$(2,10)$ & $[R_c,2.26]$: $194$ & $[2.26,3.1320]$: $343/46{,}900$ & $[3.1320,3.1321]$: $1/164$ & $[3.1321,3.43]$: $242$ & $1566$\\
$(2,30)$ & $[R_c,2.40]$: $193$ & $[2.40,3.28]$: $233/26{,}254$ & $[3.28,3.2974]$: $45/7{,}312$; $121$ & $[3.2974,3.6]$: $224$ & $1649$\\
$(2,100)$ & $[R_c,2.46]$: $182$ & $[2.46,3.3788]$: $343/40{,}868$ & $[3.3788,3.3789]$: $1/143$ & $[3.3789,3.68]$: $233$ & $1690$\\
$(3,2)$ & $[R_c,2.25]$: $122$ & $[2.25,2.9597]$: $262/69{,}188$ & $[2.9597,2.9833]$: $25/10{,}226$; $245$ & $[2.9833,3.25]$: $389$ & $1492$\\
$(4,2)$ & $[R_c,2.62]$: $131$ & $[2.62,3.25]$: $193/60{,}864$ & $[3.25,3.2721]$: $23/15{,}158$; $206$ & $[3.2721,3.5]$: $394$ & $1636$\\
$(8,2)$ & $[R_c,3.729]$: $12$ & $[3.729,4.215]$: $186/61{,}126$ & $[4.215,4.2373]$: $51/17{,}004$; $206$ & $[4.2373,4.45]$: $384$ & $2119$\\
\midrule
\multicolumn{6}{l}{Theorem~\ref{thm:cert2}(i): $[2.4375,2.45]\times[5.1,5.2]$, $16$ boxes; (ii) $15$ brackets of $R_c$.}\\
\multicolumn{6}{l}{Table~\ref{tab:values}: $10$ brackets of $\lam^*$; transversality: $9$ cells, and $9$ bisections for $R_{\mathrm e}$.}\\
\multicolumn{6}{l}{Theorem~\ref{thm:ring}: $[2.663692893,3.6]$, $2{,}358$ $R$-cells and $2{,}015{,}878$ $s$-cells; point cells at six radii with $3{,}583$ $s$-cells.}\\
\multicolumn{6}{l}{Proposition~\ref{prop:phase}: $3$ integrals.}\\
\bottomrule
\end{tabular}
\end{table*}

Certificates (Algorithms~1 and~2). For $n=2$, Algorithms~1 and~2 enclose the integrals on $0\le u\le160$ at $100$ bits of precision. The bracket half-width is $3|\hat\lam'|\delta+2\times10^{-9}$, and $s$-cells are bisected to depth at most $20$. The width of each $R$-cell is the floating-point value of $|\Phi'_{\lam^*}(0)|/3.5$ in Algorithm~1 and $|\Phi'_{\lam^*}(0)|/4$ in Algorithm~2. It is capped by $2\times10^{-3}$ to $4\times10^{-3}$ in Algorithm~1, depending on the run, and by $5\times10^{-3}$ in Algorithm~2, and it is bounded below by $10^{-8}$. Floating-point proposals use Gauss--Laguerre quadrature of order $240$. The analytic condition~\eqref{eq:gate} uses cells of width $2\times10^{-4}$. Algorithm~3 uses $t_1=0.05$ for $n\in\{1,2\}$, $1$ for $n=3$, $0.6$ for $n=4$, and $2$ for $n=8$, $R$-cells of width $10^{-4}$ to $10^{-3}$, and bisection of the $R$-cell in Step~4 to depth at most $10$. The transversality certificate encloses~\eqref{eq:gprime} at tolerance $10^{-10}$ on the gap cell; the bisection for $R_{\mathrm e}$ aims at width $10^{-10}$ and stops earlier if the sign of $g$ at a midpoint cannot be decided; all final brackets are narrower than $4\times10^{-10}$ (Table~\ref{tab:regimes}). Algorithm~4 uses tolerance $10^{-14}$ for $f(x_c,R_m)$ and $10^{-10}$ otherwise, $R$-cells of width $\min\{4\times10^{-4},R-2.663692891216\}$ on $[2.663692893,3.6]$, anchor sub-cells bisected to depth at most $10$, and floating-point proposals from Gauss--Laguerre quadrature of order $240$. The radial cutoff is $u=169$ for $n\ne2$ and for the two-dimensional transversality and two-ring certificates. After the change of variable $t=\sqrt u$, integration is over $0\le t\le13$ with interior breakpoints $1,2,3.5,5.5,9$.

Derivatives for the transversality certificate. With $a=R^2/(2v)$, $c=R^2/(4v^2)$, $\epsilon=(1-\lam)e^{-a}$, $\Delta=\lam+\epsilon\,\mathsf F_0(au)$, and $u\sim\mathrm{Gamma}(\nu+1,1)$, the derivatives of $\Phi'_\lam(0)=\frac{1-\vE^{-1}}2-h_1+h_{\vE}$, where $h_v=\E[\frac c\nu\epsilon\,\mathsf F_1(au)/\Delta]$, are
\begin{equation*}
\begin{aligned}\partial_\lam h_v&=-\E\left[\frac{c e^{-a}\mathsf F_1}{\nu\Delta^2}\right],\\
\partial_Rh_v&=\frac{R}{2v^2\nu}\E\left[\frac{B}{\Delta}-\frac{a\epsilon\mathsf F_1D}{\Delta^2}\right],\\
B&=(1-a)\epsilon\mathsf F_1+\frac{a\epsilon u}{\nu+1}\mathsf F_2,\quad
 D=\epsilon(u\mathsf F_1/\nu-\mathsf F_0),\end{aligned}
\end{equation*}
with arguments $au$, and $\cK_\lam=\sum_v\pm\E_{u\sim\mathrm{Gamma}(\nu,1)}[(1-e^{-a}\mathsf F_0(au))^2/\Delta]$, with sign $+$ for $v=1$ and $-$ for $v=\vE$. The three integrands are bounded by $\frac c\nu e^{a}(1-\lam)^{-2}$, $\frac{R}{v}\frac{1+2a+2au/\nu}{2v\nu}$, and $2e^{a+u/2}(1-\lam)^{-1}$, respectively. In the second bound the factor $R/v=\partial_R a$ multiplies both the integrand and its integrated tail, as in the archived transversality routine.

\section{Reproducing the Noise-Interval Comparison}\label{app:verify}
The new checks are in \literal{wiretap\_verification.zip}, not in the original Zenodo archive~\cite{certificates}. All inputs use the stated exact decimals.

Uniform comparison. With $a=s/2$ and $M(u)=\lambda+(1-\lambda)e^{-a}{}_0F_1(;1;au)$, radial integration gives
\[
 (\ln2)J_\lambda(s)=(1-\lambda)a-
 \int_0^\infty e^{-u}M(u)\ln M(u)\,du .
\]
The integral is the output divergence from Gaussian noise. Since $1\le{}_0F_1(;1;au)\le e^{2\sqrt{au}}$, $|\ln M|\le a+u$ and $M\le e^{a+u/2}$. The absolute tail past $T=160$ is bounded by $2e^a(T+2+a)e^{-T/2}$; the script also adds $(T+1+a)e^{-T}$. Mutual informations use 150 bits and angular losses 180 bits. Decimal boxes are checked against the balls; subsequent comparisons are rational. For a noise cell $[v_-,v_+]$, the audit also computes an upper bound $C(v_+)-J_0(S)+J_0(s_{\lceil288/v_-\rceil})$ using the outer circle. Fig.~\ref{fig:fixed} plots the lower bounds from~\eqref{eq:wide} on $[1.5,5]$ and the upper bounds from~\eqref{eq:adverse} on $[6,10]$.

Run \literal{python -B wide\_band.py} for the standard-library audit. With python-flint 0.9.0, NumPy and SciPy, \literal{\mbox{-{}-recompute}} regenerates its integrals. The $96+128$ noise cells (288 radius cells each) give floors $0.021851328$, $0.001321780$; the $48+256$ inverse-noise cells give ceilings $-0.023225146$, $-0.003568402$ bits, all rounded.

Point comparison at $v=2$. \literal{python -B verify\_interval.py \mbox{-{}-json}} encloses the lower bound in $[0.03846102003350,0.03846102003352]$ bits. It checks all 1,631 stored slopes and their tiling and reintegrates three. This baseline is used only at $v=2$.

Mass and matched-phase checks (Section~\ref{sec:tolerance}). Run \literal{python -B sensitivity.py}. Add \literal{\mbox{-{}-recompute}} to regenerate its endpoint integrals; regenerate the shared circle enclosures first with \literal{wide\_band.py \mbox{-{}-recompute} \mbox{-{}-save} wide\_band.json}. For each left noise endpoint, direct ball integration of both receiver rates gives the continuous mixture rate at $\lambda=0.05,0.18$ (224 cells) or $0.25$ (96 cells). The extra point uses $\lambda=0.05$, $v=10$. For the pure eight-phase penalty, $M_{0,1}\ge e^{-a}$ in~\eqref{eq:chiint} bounds the omitted tail by $2e^{7a-T/2}$, avoiding division by $\lambda=0$. The bound of $0.0010557204$ bits applies to the full eight-phase quantization loss, not to the truncation tail alone.

For each squared-radius cell, Bob's upper line at its ends uses $J_i^+$ and $2J_i^+-J_{i-1}^-$ ($i>0$); at $i=0$ use slope $1$, an upper bound on $J_0'(0)=1/(2\ln2)$. Subtract Eve's chord-interpolated lower value at each end. \literal{python -B matched\_numeric.py} instead integrates the finite alphabets with Cartesian Gaussian rules of orders 40 and 56; its outputs are point estimates.